\documentclass[aps,twocolumn,prapplied,notitlepage,superscriptaddress,floatfix]{revtex4-2}

\usepackage{amsmath,amssymb}
\usepackage{dsfont}
\usepackage{graphicx}
\usepackage{physics}
\usepackage{mathtools}
\usepackage{bbold}
\usepackage{bm}
\usepackage{pifont}
\usepackage{booktabs}
\usepackage{multirow}
\usepackage[dvipsnames]{xcolor}
\usepackage[T1]{fontenc}
\usepackage{standalone}
\usepackage{tikz}
\usepackage[switch,columnwise]{lineno}

\usetikzlibrary{arrows.meta,fit,backgrounds,calc,decorations.markings,decorations.pathmorphing,decorations.pathreplacing}
\usepackage[colorlinks,urlcolor=blue,linkcolor=blue,citecolor=blue]{hyperref}
\usepackage{orcidlink}

\graphicspath{{../QTML/figs/}{../QTML/}{QTML/figs/}{figs/results/}{figs/}}

\newcommand{\Ec}{\mathbf{E}_c}
\newcommand{\tc}{t_c}

\begin{document}
\title{Learning Quantum Dot Arrays From Sets of Charge Stability Diagrams}

\author{Bartosz Kreft \orcidlink{0009-0007-8247-219X}} \author{Evert van Nieuwenburg \orcidlink{0000-0003-0323-0031}}

\affiliation{Instituut-Lorentz, Universiteit Leiden, Niels Bohrweg 2, 2333 CA Leiden, The Netherlands} \affiliation{$\langle aQa^L\rangle$ Applied Quantum Algorithms, Leiden University, The Netherlands} \affiliation{Leiden Institute of Advanced Computer Science, Leiden University, The Netherlands}

\author{Jan A. Krzywda \orcidlink{0000-0001-6449-1396}}

\affiliation{Instituut-Lorentz, Universiteit Leiden, Niels Bohrweg 2, 2333 CA Leiden, The Netherlands} \affiliation{$\langle aQa^L\rangle$ Applied Quantum Algorithms, Leiden University, The Netherlands} \affiliation{Leiden Institute of Advanced Computer Science, Leiden University, The Netherlands} \affiliation{SURF B.V., Utrecht, The Netherlands}

\date{\today}

\begin{abstract}
Tuning arrays of gate-defined quantum dots is a high-dimensional optimisation problem that needs to be accelerated before a semiconductor quantum processor can operate at scale. Automated tuning so far analyses one charge stability diagram (CSD) at a time, usually sequentially extracting information from isolated double dot voltage sweeps. Additional dots besides the chosen pair add and bend transition lines, so that the CSDs of pairs of dots on one device are correlated. Our model uses these correlations by reading a set of CSDs (of one multi-dot device), each labelled with the two gates it sweeps and the corresponding voltage window. It predicts the charging energies, lever arms and tunnel couplings of all dots in one forward pass. The model is trained on simulated CSDs, with the constant-interaction model plus tunnelling, finite temperature and a charge sensor, and tested on newly simulated devices. It predicts charging energies and lever arms with $R^2\ge0.96$ and nearest-neighbour tunnel couplings, read from the curvature of the transitions, with $R^2\ge0.92$. In addition, by training a network on three-dot sub-systems, we reconstruct a five-dot array without retraining by tiling it with overlapping patches. The predictions stay useful under charge noise on the sensor dot, and with just 11\% of the pixels measured. Virtual gates built from the predicted lever arms reduce the median line tilt from $15^\circ$ to $0.5^\circ$. This is a first step toward learned, global tuning of large spin-qubit arrays.
\end{abstract}

\maketitle

\section{Introduction}
\label{sec:intro}

Gate-defined spin qubits in silicon and germanium are a promising platform for scalable quantum processors~\cite{RevModPhys.95.025003}. Devices have grown from double dots to 16-dot crossbar arrays~\cite{borsoi2024shared}, twelve-qubit arrays from a 300\,mm line~\cite{george2024twelve}, an 18-qubit germanium array operated simultaneously~\cite{Dijkema2026SimultaneousOO} and a 54-dot silicon processor with cryogenic CMOS control~\cite{hrl2026digitally}. Each device must be tuned: its gates must form the dots, load the target charges, compensate cross-talk and set the tunnel couplings~\cite{Zwolak2021ColloquiumAI}. Despite rapid progress in autonomous tuning, getting Rabi oscillations in a single double dot still takes more than 20\,h~\cite{schuff2026fully}, while gate virtualisation takes several hours~\cite{PhysRevX.15.021034}. With the rapid growth of devices, remaining cross-talk makes tuning the major obstacle for scaling.

Typically the characterisation of gate-defined quantum dots that host spin qubits is obtained through a charge stability diagram (CSD). It measures the response of the system (e.g., the conductance of a nearby charge sensor) to changes in two gate voltages, producing a two-dimensional map showing the transition lines where an electron moves within the system. Recent progress in tuning automation has relied on a local view of the device, where each CSD is analysed individually, including classical image analysis~\cite{baart2016computer, lapointe2020algorithm, ziegler2023automated}, CSD classifiers~\cite{kalantre2019machine, zwolak2020autotuning, darulova2020autonomous, durrer2020automated, czischek2022miniaturizing, yon2024robust}, segmentation networks~\cite{hader2025automated, samaha2026automatic}, transformer-based triple-point detection~\cite{marchand2025end} and diffusion-based reconstruction~\cite{hernandes2026reconstructing}. For tuning larger devices, a pair-by-pair approach dominates \cite{moon2020machine, teske2019machine, liu2022automated, zubchenko2024bootstrapping, kovach2024batis, severin2024cross}, including ray-based methods~\cite{zwolak2021ray, ziegler2023tuning, chatterjee2022autonomous} and their sequential application to virtualisation of a ten-dot germanium array~\cite{PhysRevX.15.021034}. To our knowledge, no learned model has so far processed several CSDs of a device as one input.

Each CSD is a two-dimensional cut through the charge-stability polytope of the whole array, so dots outside the swept pair add transition lines, bend existing ones and make the sensor signal jump (Sec.~\ref{sec:background}). Gate cross-talk can be removed by gate virtualisation~\cite{volk_loading_2019}. It is typically learned sequentially pair-by-pair with multiple retuning rounds. Another bottleneck is the tunnel coupling $\tc$, which sets the exchange interaction of two-qubit gates~\cite{burkard1999coupled, PhysRevB.75.085324}. In a CSD it appears as the curvature of the transition lines near a triple point, typically a much finer feature than the size of a Coulomb diamond. It is often measured pair by pair with dedicated detuning sweeps~\cite{dicarlo2004differential, vandiepen2018automated}, and training data cannot be simulated within CI-model-based simulators~\cite{vanstraaten2024qarray, hader2024simcats}.

\begin{figure}[htb!]
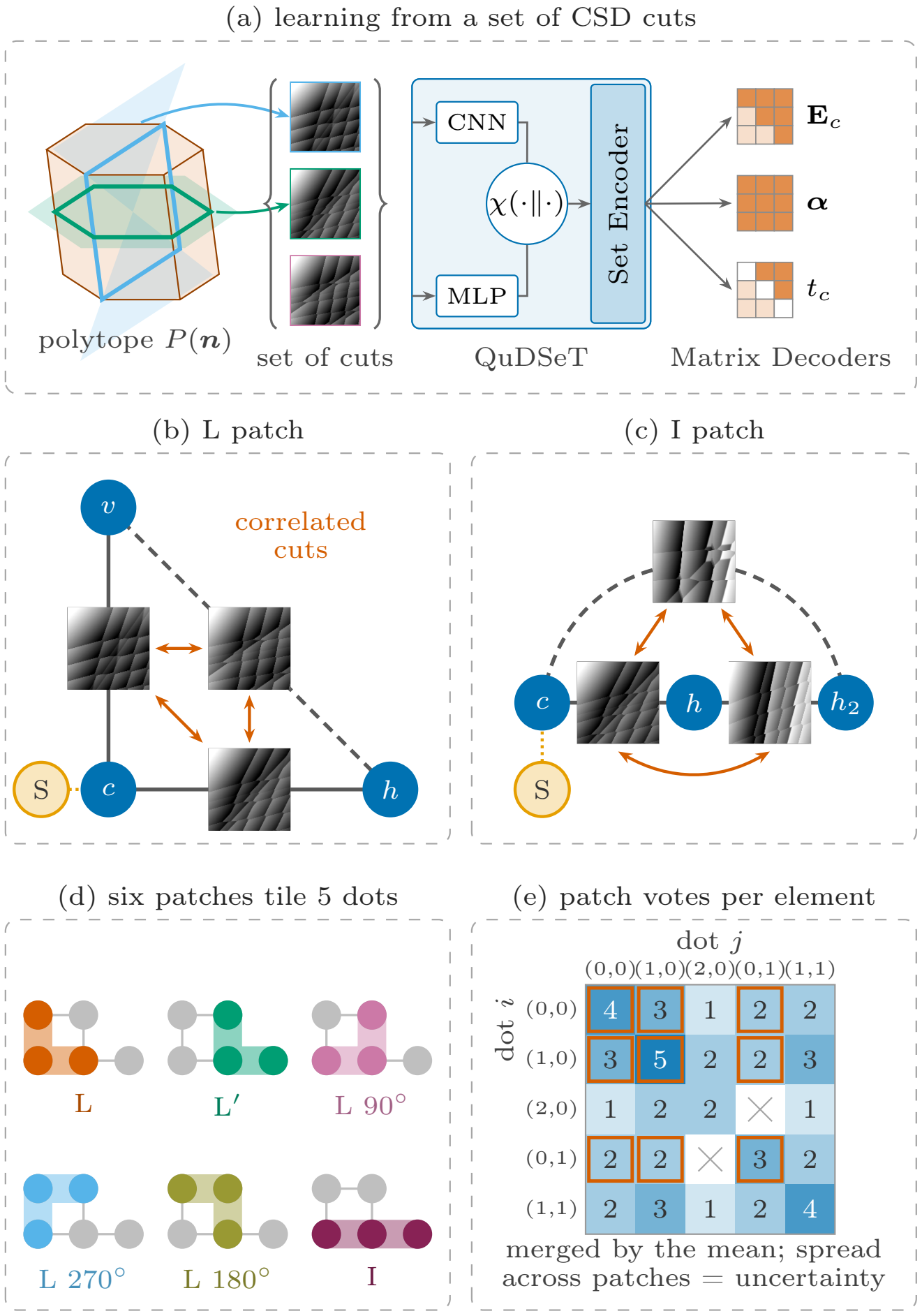

  {\centering\includestandalone[width=\columnwidth]{QDST_patching_fig}\par}
  \caption{\textbf{Concept, training patches and patching of larger arrays.} (a)~Each CSD is a two-dimensional cut through the charge-stability polytope of the whole array (two cuts and their sections shown in colour). QuDSeT encodes every cut with the same CNN, attends across the set of cuts and returns the charging energies $\Ec$, lever arms $\bm\alpha$ and tunnel couplings $\tc$ in one forward pass (dark: predicted, light: mirrored by symmetry). The network works with three-dot patches with a shared sensor S: (b)~an L (corner $c$, vertical arm $v$, horizontal arm $h$) and (c)~an I (three dots in a row). (d)~The five-dot test array is covered by six overlapping patches, five L orientations and one I. Dots are labelled by their grid position $(x,y)$ in units of the pitch, with the sensor at $(-1,0)$, and the slot order $(c,v,h)$ maps each patch prediction back onto the array. (e)~Number of patches that predict each element $(i,j)$ of $\Ec$, $\bm\alpha$ and $\tc$; orange frames mark the $3\times3$ block of the L patch. Elements are merged by the mean over patches and their spread is reported in Sec.~\ref{sec:res_generalize}. The pair $(2,0)$--$(0,1)$ is in no patch and is not predicted.}
  \label{fig:1geometry}\label{fig:concept}
\end{figure}

We replace these sequential steps by learning from a set of CSDs, similarly to what end-to-end models have done for other inverse problems in science~\cite{jumper_highly_2021}. Our model, QuDSeT (Quantum Dot Set Transformer), built on a Set Transformer~\cite{lee_set_2019}, reads any number of CSD cuts of one device. It is trained to predict the charging energies $\Ec$, lever arms $\bm\alpha$ and tunnel couplings $\tc$ in one forward pass (Fig.~\ref{fig:concept}a), with a shared latent space exploiting the correlations between the cuts and predicted parameters. The training data come from the QDarts simulator~\cite{SciPostPhysCodeb.43}, which adds tunnel coupling, finite temperature and a charge-sensor model (App.~\ref{app:dataset}) to the CI model. As a proof of principle, for this paper, the network trains on three-dot sub-systems, with a shared sensor (Fig.~\ref{fig:concept}b,c), and tiles larger arrays with overlapping sub-systems (Fig.~\ref{fig:concept}d,e).

Our central result is a proof of principle, on simulated but non-ideal datasets. Specifically, we demonstrate: (i) learning on a set of CSDs: one network accepts any number of cuts in any order, refining the predictions with each additional cut, (ii) to our knowledge, the first learned prediction of $\tc$ jointly with $\bm\alpha$ and $\Ec$ from wide-range CSDs, without per-diagram fits ($R^2 \geq 0.96$ for every element of $\Ec$ and $\bm\alpha$, $R^2 \geq 0.92$ for nearest-neighbour $\tc$, with all three cuts of a three-dot device), (iii) zero-shot transfer from three-dot sub-systems to a five-dot array by patching, (iv) robustness to noise, resolution and sparse sampling, (v) virtual gates built from the predicted lever arms cut the median line tilt from $15^\circ$ to $0.5^\circ$ (Sec.~\ref{sec:res_virt}), (vi) data efficiency: $30\,600$ training devices ($\approx9\times10^4$ CSDs) suffice, against $5\times10^5$ CSDs for the closest transformer-based CSD model~\cite{marchand2025end}.

 The paper is organised so that Sections~\ref{sec:background} and \ref{sec:methods} can be read independently. Section~\ref{sec:background} gives the physics of CSDs and the simulated datasets, and Sec.~\ref{sec:methods} the QuDSeT architecture. Section~\ref{sec:results} presents the results, Sec.~\ref{sec:discussion} discusses their limits and extensions, and Sec.~\ref{sec:conclusion} concludes. The appendices give the CI model, the dataset construction, the noise model, the training details, ablations and the benchmark protocol.

\section{Charge stability diagrams of quantum dot arrays}
\label{sec:background}
This section sets out the physics needed to define the learning task: the constant-interaction description of a dot array, the cross-talk that couples its CSDs, the effect of tunnel coupling, and the signatures that the three target matrices leave in a CSD. The description holds for electrons in silicon and for holes in germanium~\cite{RevModPhys.95.025003, scappucci2021germanium}. For concreteness we use parameters typical of Si/SiGe devices.

\begin{figure}[htb!]
  {\centering\begin{tikzpicture}[
  font=\fontsize{11.1}{13.5}\selectfont,
  >={Stealth[length=2.4mm,width=1.7mm]},
  note/.style ={font=\fontsize{11.1}{13.5}\selectfont, text=black!75, align=center},
  small/.style={font=\fontsize{11.1}{13.5}\selectfont},
  plabel/.style={font=\fontsize{11.1}{13.5}\selectfont\bfseries, anchor=north west},
  qd/.style   ={circle, draw=#1, fill=#1, text=white, minimum size=8.5mm, inner sep=0pt},
  gate/.style ={draw=black!55, fill=black!12, rounded corners=1.5pt, minimum width=10.5mm,
                minimum height=4.5mm, inner sep=0pt, font=\fontsize{11.1}{13.5}\selectfont},
  wire/.style ={black!60, line width=0.94pt},
  capc/.style ={wire, decoration={markings, mark=at position 0.5 with {
                  \fill[white] (-1.3pt,-3.4pt) rectangle (1.3pt,3.4pt);
                  \draw[black!75, line width=1.22pt] (-1.3pt,-3.4pt) -- (-1.3pt,3.4pt)
                                                   (1.3pt,-3.4pt) -- (1.3pt,3.4pt);}},
                postaction=decorate},
  xcap/.style ={capc, dash pattern=on 2pt off 1.5pt},
  tun/.style  ={<->, black!80, line width=0.94pt, decorate,
                decoration={snake, amplitude=.7pt, segment length=3.5pt, pre length=2pt, post length=2pt}},
  lvl/.style  ={line width=1.89pt, #1},
  old/.style  ={line width=1.08pt, black!35, dash pattern=on 2pt off 1.5pt},
  fermi/.style={black!55, line width=0.81pt, dash pattern=on 3pt off 2pt},
  mv/.style   ={->, line width=1.08pt, #1},
  l1/.style   ={dotA, line width=1.49pt},
  l2/.style   ={dotB, line width=1.49pt},
  l3/.style   ={dotC, line width=1.49pt},
  lint/.style ={black!85, line width=1.49pt},
]
\definecolor{dotA}{HTML}{2A78D6}   
\definecolor{dotB}{HTML}{EB6834}   
\definecolor{dotC}{HTML}{1BAF7A}   

\begin{scope}[shift={(0,0)}, scale=1.2]
  \node[plabel] at (-0.6,4.75) {(a)};
  \coordinate (D1) at (0,2.2);  \coordinate (D2) at (2.2,2.2);  \coordinate (D3) at (1.1,3.75);
  \coordinate (G1) at (0,0.65); \coordinate (G2) at (2.2,0.65);
  \draw[capc]  (G1) -- (D1);
  \draw[capc]  (G2) -- (D2);
  \draw[xcap] (G1) -- (D2);
  \draw[capc] (D1) -- (D2);
  \draw[capc] (D1) -- (D3);
  \draw[capc] (D2) -- (D3);
  \draw[tun] ($(D1)+(.3,.42)$) -- ($(D2)+(-.3,.42)$);
  \node[qd=dotA] at (D1) {1};  \node[qd=dotB] at (D2) {2};  \node[qd=dotC] at (D3) {3};
  \node[gate] at (G1) {$v_1$};  \node[gate] at (G2) {$v_2$};
  \node[small, anchor=east]  at ($(G1)!.5!(D1)+(-.12,0)$) {$C_{DG,11}$};
  \node[small, anchor=west]  at ($(G2)!.5!(D2)+(.12,0)$) {$C_{DG,22}$};
  \node[small, anchor=north, rotate=35.2] at ($(G1)!.5!(D2)+(.03,-.08)$) {$C_{DG,21}$};
  \node[small, anchor=north] at ($(D1)!.5!(D2)+(0,-.12)$) {$C_{m,12}$};
  \node[small, anchor=east]  at ($(D1)!.5!(D3)+(-.08,.1)$) {$C_{m,13}$};
  \node[small, anchor=west]  at ($(D2)!.5!(D3)+(.08,.1)$) {$C_{m,23}$};
  \node[small, anchor=south] at ($(D1)!.5!(D2)+(0,.48)$) {$t_{12}$};
  \node[note, anchor=north] at (1.1,0.2)
    {$\Ec=\tfrac{e^2}{2}\mathbf{C}_{DD}^{-1}$\\ $\bm\alpha=\mathbf{C}_{DD}^{-1}\mathbf{C}_{DG}$};
\end{scope}

\begin{scope}[shift={(0.3,-6.4)}, xscale=1.85, yscale=1.15]
  \node[plabel] at (-0.6,3.95) {(c)};
  \draw[fermi] (-0.2,1.6) -- (2.65,1.6) node[small, anchor=south east, text=black!60, inner sep=1pt] {$\mu_F$};
  \foreach \x/\c/\i/\d in {0.25/dotA/1/1.95, 1.25/dotB/2/0.4, 2.25/dotC/3/0.25} {
    \draw[old] (\x-.3,3.3) -- (\x+.3,3.3);
    \draw[lvl=\c] (\x-.3,3.3-\d) -- (\x+.3,3.3-\d);
    \draw[mv=\c] (\x,3.3) -- (\x,3.3-\d+.05);
    \node[qd=\c, minimum size=6.2mm, font=\fontsize{11.1}{13.5}\selectfont] at (\x,0.75) {\i};
  }
  \node[small, anchor=west, text=dotA] at (0.27,2.75) {$\alpha_{11}$};
  \node[small, anchor=south, text=dotB] at (1.25,3.33) {$\alpha_{21}$};
  \node[small, anchor=south, text=dotC] at (2.25,3.33) {$\alpha_{31}$};
  \node[note, anchor=north] at (1.25,0.2) {$\delta\mu_i=-|e|\,\alpha_{i1}\,\delta v_1$};
\end{scope}

\begin{scope}[shift={(6.5,-6.4)}, xscale=1.85, yscale=1.15]
  \node[plabel] at (-0.6,3.95) {(d)};
  \draw[fermi] (-0.2,1.6) -- (2.65,1.6) node[small, anchor=south east, text=black!60, inner sep=1pt] {$\mu_F$};
  \draw[lvl=dotA] (-.05,1.25) -- (.55,1.25);
  \fill[dotA!70!black] (.25,1.37) circle (1.4pt);
  \draw[lvl=dotA] (-.05,3.75) -- (.55,3.75);
  \draw[<->, black!70, line width=0.81pt] (.25,1.33) -- (.25,3.67);
  \node[small, anchor=west] at (.3,2.5) {$2E_{c,11}$};
  \foreach \x/\c/\d in {1.25/dotB/0.75, 2.25/dotC/0.5} {
    \draw[old] (\x-.3,2.1) -- (\x+.3,2.1);
    \draw[lvl=\c] (\x-.3,2.1+\d) -- (\x+.3,2.1+\d);
    \draw[mv=\c] (\x,2.1) -- (\x,2.1+\d-.05);
  }
  \node[small, anchor=south, text=dotB] at (1.25,2.9) {$2E_{c,21}$};
  \node[small, anchor=south, text=dotC] at (2.25,2.65) {$2E_{c,31}$};
  \foreach \x/\c/\i in {0.25/dotA/1, 1.25/dotB/2, 2.25/dotC/3}
    \node[qd=\c, minimum size=6.2mm, font=\fontsize{11.1}{13.5}\selectfont] at (\x,0.75) {\i};
  \node[note, anchor=north] at (1.25,0.2) {$\delta\mu_i=2E_{c,i1}\,\delta n_1$};
\end{scope}

\begin{scope}[shift={(5.15,0.1)}, scale=1.3]
  \node[plabel] at (-0.85,4.46) {(b)};
  \begin{scope}
    \clip (0,0) rectangle (4.2,4.2);
    \input{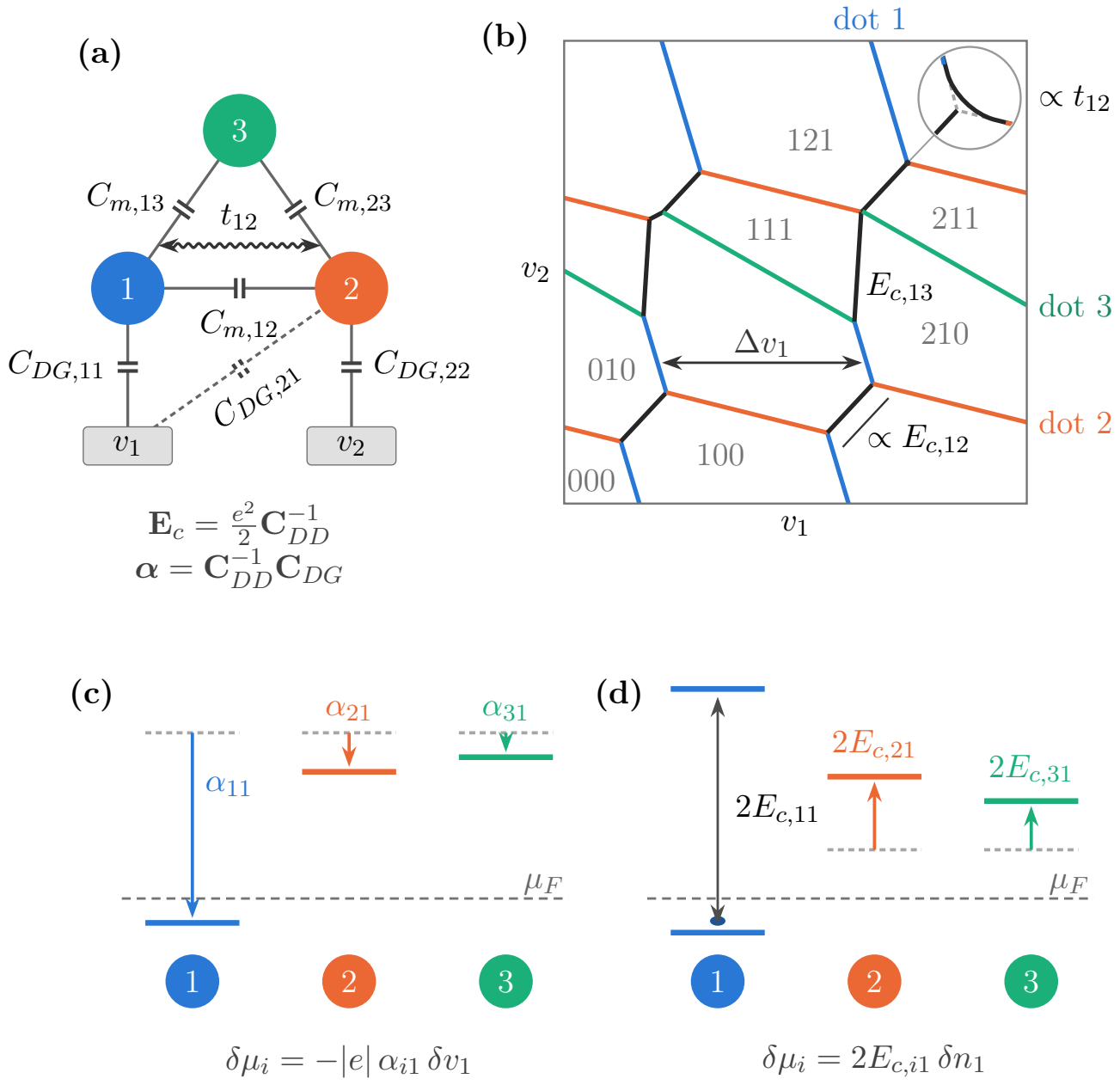}
  \end{scope}
  \draw[black!55, line width=0.68pt] (0,0) rectangle (4.2,4.2);
  \node[anchor=north] at (2.1,-0.03) {$v_1$};
  \node[anchor=east]  at (-0.03,2.1) {$v_2$};
  \foreach \n/\d/\t in {n000/{-.05,-.1}/000, n100/{0,0}/100, n010/{0,0}/010, n210/{.25,-.22}/210,
                         n111/{0,0}/111, n211/{0,0}/211, n121/{0,0}/121}
    \node[font=\fontsize{11.1}{13.5}\selectfont, text=black!55] at ($(\n)+(\d)$) {\t};
  \draw[<->, black!80, line width=0.81pt] ($(d1n010)+(.04,0)$) -- ($(d1n110)+(-.04,0)$)
    node[midway, small, anchor=south, inner sep=1.5pt] {$\Delta v_1$};
  \draw[black!80, line width=0.68pt] ($(ia110i12)+(.14,-.13)$) -- ($(ib110i12)+(.14,-.13)$);
  \node[small, anchor=north west, inner sep=1pt] at ($(ia110i12)!.5!(ib110i12)+(.12,-.12)$) {$\propto E_{c,12}$};
  \node[small, text=dotC!80!black, anchor=west] at (4.22,1.8) {dot 3};
  \node[small, anchor=west, inner sep=1pt] at ($(ia111i13)!.5!(ib111i13)+(.04,-.2)$) {$E_{c,13}$};
  \node[small, text=dotA, anchor=south] at (2.78,4.22) {dot 1};
  \node[small, text=dotB, anchor=west]  at (4.22,0.74) {dot 2};
  \coordinate (ins) at (3.68,3.68);
  \draw[black!40, line width=0.54pt] (ib121i12) -- (ins);
  \fill[black!80] (ib121i12) circle (.8pt);
  \begin{scope}[shift={(ins)}, scale=.8]
    \draw[black!40, line width=0.68pt, fill=white] (0,0) circle (.58);
    \clip (0,0) circle (.56);
    \coordinate (tp) at (-.14,-.14);
    \draw[old] ($(tp)+(-.2,.75)$) -- (tp) -- ($(tp)+(.76,-.19)$);
    \draw[lint] (tp) -- ($(tp)+(-.55,-.59)$);
    \draw[lint, rounded corners=13pt] ($(tp)+(-.2,.75)$) -- (tp) -- ($(tp)+(.76,-.19)$);
    \draw[l1] ($(tp)+(-.15,.52)$) -- ($(tp)+(-.2,.75)$);
    \draw[l2] ($(tp)+(.55,-.14)$) -- ($(tp)+(.76,-.19)$);
  \end{scope}
  \node[small, anchor=west] at (4.22,3.68) {$\propto t_{12}$};
\end{scope}
\end{tikzpicture}\par}
  \caption{\textbf{Charge stability diagram and cross-talk in a three-dot device.} (a)~Capacitance model: each plunger gate couples mostly to its own dot and weakly to the others (dashed); the dots couple through $C_{m,ij}$ and $t_{ij}$. (b)~CSD of dots 1 and 2 with exaggerated cross-couplings, labelled by the occupations $n_1n_2n_3$. The lines of dot 1 (blue) are spaced by $\Delta v_1=2E_{c,11}/(|e|\alpha_{11})$ and tilted by $\theta_1$. The interdot segments (black) have a length set by $E_{c,12}$. Dot 3 adds its own line (green), where the lines of dot 1 jump. Inset: $t_{12}$ rounds the triple point (dashed: $t_{12}=0$). (c)~Gate cross-talk: $v_1$ shifts $\mu_1$ through $\alpha_{11}$ and the other dots through the smaller $\alpha_{21}$, $\alpha_{31}$. (d)~Charge cross-talk: an electron added to dot 1 raises the levels of dots 1, 2 and 3 by $2E_{c,11}$, $2E_{c,21}$ and $2E_{c,31}$.}
  \label{fig:crosstalk}\label{fig:elevators}
\end{figure}

\subsection{Constant-interaction model and cross-talk}
\label{sec:bg_opt}\label{sec:bg_picture}
Consider an array of $K$ dots with plunger voltages $\bm{v}\in\mathbb{R}^K$ and integer occupations $\bm{n}\in\mathbb{Z}^K$. In the constant-interaction (CI) model~\cite{RevModPhys.75.1, schroer2007triple} the dots and gates form a network of capacitors (Fig.~\ref{fig:crosstalk}a): dot $i$ couples to gate $j$ through $C_{DG,ij}$, to dot $j$ through the mutual capacitance $C_{m,ij}$ and to ground through $C_{0,i}$. They define the Maxwell capacitance matrix $\mathbf{C}_{DD}$, with the total capacitance $C_{\Sigma i}=C_{0,i}+\sum_g C_{DG,ig}+\sum_{j\neq i}C_{m,ij}$ on the diagonal and $-C_{m,ij}$ off it. The electrostatic energy is
\begin{align}
    E(\bm{v}, \bm{n}) &= \tfrac{1}{2}(\bm{n}|e| - \mathbf{C}_{DG}\bm{v})^{T}\mathbf{C}_{DD}^{-1}(\bm{n}|e| - \mathbf{C}_{DG}\bm{v}) \nonumber\\
    &= \bm{n}^T\Ec\,\bm{n} - |e|\,\bm{n}^T\bm{\alpha}\,\bm{v} + f(\bm{v}),
    \label{eq:ci}
\end{align}
with the charging-energy matrix $\Ec=\tfrac{e^2}{2}\mathbf{C}_{DD}^{-1}$ and the lever-arm matrix $\bm{\alpha}=\mathbf{C}_{DD}^{-1}\mathbf{C}_{DG}$, the quantities the network predicts (App.~\ref{app:dataset}). $f(\bm v)$ does not depend on $\bm n$. Tuning means finding voltages $\bm{v}$ at which the ground state $\arg\min_{\bm{n}} E(\bm{v},\bm{n})$ is the target occupation. The boundaries $E(\bm{v},\bm{n})=E(\bm{v},\bm{n}')$ are the charge transitions, seen as steps in the signal of a nearby charge sensor. They enclose the polytopes $P(\bm{n})=\{\bm{v}: \bm{n}=\arg\min_{\bm{n}'}E(\bm{v},\bm{n}')\}$, the regions of voltage space with a fixed ground state~\cite{krause2022polytopes, krause2022diamonds}. A CSD is the cut of this arrangement of polytopes by the plane of two swept plunger gates, with all other gates fixed (Fig.~\ref{fig:concept}a). More general sweeps are possible. In this paper we restrict each axis of a CSD to a single plunger gate. We assume the barrier gates, which in principle allow control of the tunnel couplings, are held at fixed voltages.

The electrochemical potential of dot $i$ follows from Eq.~\eqref{eq:ci},
\begin{align}
  \mu_i(\bm v,\bm n) &= E(\bm v,\bm n+\bm e_i)-E(\bm v,\bm n) \nonumber\\
  &= E_{c,ii} + 2\sum_j E_{c,ij}\,n_j - |e|\sum_j \alpha_{ij}\,v_j ,
  \label{eq:mu}
\end{align}
and an electron enters dot $i$ from the reservoir once $\mu_i$ falls below the Fermi level. We assume the dots exchange electrons with the reservoir fast enough to stay in their ground state, so the Fermi level is fixed and the same for all dots.

Equation~\eqref{eq:mu} contains two kinds of cross-talk (Fig.~\ref{fig:crosstalk}c,d). The cross lever arms $\alpha_{ij}$ couple gate $j$ to dot $i$, and the off-diagonal charging energies $E_{c,ij}$ couple the charge of dot $j$ to dot $i$. Virtual gates, combinations of the plunger voltages that diagonalise $\bm\alpha$, remove the first, so that each virtual gate moves only its own dot~\cite{volk_loading_2019} (Sec.~\ref{sec:res_virt}). The second remains, since $\Ec$ does not depend on the gates.

The CI model has no tunnel coupling. A finite $t_{ij}$ between neighbouring dots hybridises the charge states on either side of an interdot transition and rounds it over $\sim t_{ij}/(|e|\alpha)$ in voltage. Temperature also broadens the transitions, and the two effects are separated only by their temperature dependence~\cite{dicarlo2004differential}.

Each parameter thus leaves its own mark on a CSD (Fig.~\ref{fig:crosstalk}b). The lines of dot $i$ are spaced by the charging voltage $\Delta v_i = 2E_{c,ii}/(|e|\alpha_{ii})$~\cite{hanson2007spins} and tilted by $\tan\theta_i=\alpha_{ij}/\alpha_{ii}$. The off-diagonal $E_{c,ij}$ open the rectangular cells into hexagons, set the length of the interdot segments and make the lines jump where they cross a line of another dot. The tunnel couplings set the curvature at the triple points. The line positions fix only ratios such as $\alpha_{ij}/\alpha_{ii}$ and $E_{c,ij}/\alpha_{ii}$: a common rescaling $\Ec\to\eta\Ec$, $\bm\alpha\to\eta\bm\alpha$ leaves every transition of the CI model in place, since the potentials of Eq.~\eqref{eq:mu} are multiplied by $\eta$ and their zeros stay where they are. The scale $\eta$ must come from features fixed in energy, such as the thermal width of the transitions and the sensor response, which are the same for all our simulated devices (Sec.~\ref{sec:discussion}).

\subsection{Simulated devices and datasets}
\label{sec:data}
\label{sec:bg_quantities}
We simulate devices with QDarts~\cite{SciPostPhysCodeb.43}, which adds tunnel coupling, finite temperature and a charge sensor to the CI model. The unit of training is a three-dot sub-system with one shared sensor dot: an L-shape of a corner dot $c$ and two arms $v$ and $h$, or an I-shape of three dots in a row (Fig.~\ref{fig:1geometry}b,c), each giving three CSDs. Each device is generated in three steps (App.~\ref{app:dataset}). First, the dot and sensor positions are scattered around a base lattice with pitch $d_0 = 70$~nm. Second, we use the drawn geometry to determine the capacitances (power-law dependence on the dot distance $d$) and tunnel couplings (exponential decay). To partially uncorrelate the parameters, we multiply them by random relative perturbations ($3\%$ for the capacitances, $40\%$ for the tunnel couplings). Third, we pick a voltage range to cover 2.5--5 Coulomb diamonds at a resolution of 128--200 pixels, with a random offset of the scan window. To make cross-talk and the additional transitions of the inactive gates visible, we set their plunger voltages at $30$--$70\%$ of the first electron transition.

\begin{table}[t]
  \centering
  \small
  \begin{tabular}{@{}lccc@{}}
  \toprule
  Target & diagonal & nn & nnn \\
  \midrule
  $\Ec$ (meV) & $2.62\pm0.69$ & $0.33\pm0.18$ & $0.17\pm0.09$ \\
  $\bm\alpha$ & $0.101\pm0.033$ & $0.032\pm0.011$ & $0.018\pm0.006$ \\
  $\tc$ ($\mu$eV) & -- & $35\pm25$ & $4.6\pm3.3$ \\
  \bottomrule
  \end{tabular}
  \caption{Targets of the L configuration: mean $\pm$ standard deviation over $1000$ simulated devices, for the diagonal elements and for the nearest-neighbour (nn: $c$--$v$, $c$--$h$) and next-nearest (nnn: $v$--$h$) off-diagonal elements. The cross lever arms pool $\alpha_{ij}$ and $\alpha_{ji}$.}
  \label{tab:target_stats}
\end{table}

Table~\ref{tab:target_stats} lists the resulting spread of the targets, and Fig.~\ref{fig:dataset_hist} their full distributions. All devices include tunnel coupling and finite temperature. The noisy sets (N2) add fast and slow charge noise of $1~\mu$eV on the sensor-dot potential, at which the visibility of the transition lines drops to $0.80$ (App.~\ref{app:noise}). Table~\ref{tab:datasets} lists the datasets and the networks trained on them.

\begin{table}[t]
  \centering
  \small
  \resizebox{\columnwidth}{!}{%
  \begin{tabular}{@{}lllll@{}}
  \toprule
  Dataset & Layout & Noise & Devices & Network / use \\
  \midrule
  70-3L-N0-S1 & L, 3 cuts & -- & $4\times10^4$ & QuDSeT-3L (3 seeds), Fig.~\ref{fig:cuts_glyph} \\
  \quad + mask & L, 3 cuts & 11\% pixels & $4\times10^4$ & QuDSeT-3L-mask, Fig.~\ref{fig:masked} \\
  70-3L-N2-S1 & L, 3 cuts & N2 & $4\times10^4$ & QuDSeT-3L-N2, Fig.~\ref{fig:noisy} \\
  70-4IL-N0-S1 & L and I in 4 dots & -- & $4\times10^4$ & QuDSeT-4IL, Fig.~\ref{fig:gen_graph} \\
  70-5H-4IL-9cut & 5 dots, 9 cuts & -- &  $2\times10^3$  & zero-shot test, Fig.~\ref{fig:gen_graph} \\
  70-3L-4IL-N0-S1-ctrl & L, 3 cuts & -- &  $4\times10^4$ & control, Fig.~\ref{fig:gen_graph} \\
  \bottomrule
  \end{tabular}}
  \caption{Datasets and networks. All devices: pitch $70$~nm, one sensor, 128--200\,px, 2.5--5 diamonds per cut. Test sets: 10\% of the devices (4000), unless a caption states a separate set of 1000 newly simulated devices from the same distribution. The mask keeps every third pixel in each direction. }
  \label{tab:datasets}
\end{table}

\section{Network architecture}
\label{sec:methods}
This section describes QuDSeT (Quantum Dot Set Transformer) and how it was trained and evaluated (Sec.~\ref{sec:training}).

The model receives two inputs per cut: a CSD image and a context vector. Each image is the raw floating-point sensor signal of the cut, normalised independently with robust statistics~\cite{Huber2009, sklearn} (median subtracted, divided by the spread between the 1st and 99th percentiles, clipped to $[-5, 5]$) and resized bilinearly to $128 \times 128$ pixels. The context vector provides the voltage range along both scan axes and the two gate-space vectors spanning the scan plane, without the sensor-gate components, giving a length of $2(N_g - 1) + 4 = 10$ for our four-gate devices. A minibatch of $M$ devices is thus an image tensor $x \in \mathbb{R}^{M \times B \times 1 \times 128 \times 128}$ and a context tensor $C \in \mathbb{R}^{M \times B \times 10}$. The targets are the $N \times N$ working-dot blocks of the parameter matrices. We predict only the unique elements, the upper triangle with the diagonal for $E_c$, without it for $t_c$, and the full matrix for $\alpha$, giving 6, 3, and 9 components for $N = 3$. Because tunnel couplings span several orders of magnitude, they are mapped to $\log(1 + t_c)$, with $t_c$ in meV. Each target component is then standardised by its median and interquartile range, computed on the training set alone and applied unchanged to the validation and test sets, and the loss is evaluated in this standardised space.
\subsection{QuDSeT for CSDs}
\label{sec:arch}
From the CI perspective, any two CSDs of the same system are projections of the same underlying capacitance network. Each CSD captures detailed information about the two underlying dots, but also partial information about the whole device. The cuts of one device are therefore correlated rather than independent, and our goal is to exploit these correlations to predict the parameter matrices of the whole device from the set of its cuts. In contrast, the order in which the cuts are listed carries no physical information. With $z_b$ denoting cut $b$ together with its gate settings, the model’s prediction $F$ should thus be invariant under every reordering of the cuts,
\begin{equation}
F\big(z_{\pi(1)}, \dots, z_{\pi(B)}\big) = F\big(z_1, \dots, z_B\big)
\label{eq:perm_inv}
\end{equation}
for all permutations $\pi \in S_B$, so that $F$ is a function of the set of cuts. We enforce Eq.~\eqref{eq:perm_inv} directly in the architecture with the Set Transformer~\cite{lee_set_2019}, without relying on permuted training data. This guarantees invariance for every input and reduces the hypothesis space.

QuDSeT maps the set of pairs $z_b = (X_b, c_b)$, $b = 1, \dots, B$, of preprocessed cuts $X_b$ and their context vectors $c_b$ to one $N \times N$ matrix per target quantity: the charging energies $\mathbf{E}_c$, the lever arms $\alpha$ and the tunnel couplings $t_c$ of the device's $N$ working dots. It consists of four components: a shared CNN that extracts features from each cut, a context encoder that attaches the gate settings of each cut to its features, a set encoder that combines the information of all cuts, and one query-based decoder per target quantity that predicts the matrix elements. Figure~\ref{fig:concept}(a) shows the resulting data flow (see App.~\ref{app:arch} and Fig.~\ref{fig:arch} for details).

\paragraph{Cut encoder.} The device parameters are encoded in the local geometry of the CSD, from the slopes of the transition lines to their spacings (Sec.~\ref{sec:bg_picture}). Moreover, the honeycomb pattern repeats several times within a scan window~\cite{RevModPhys.75.1}. A convolutional neural network (CNN)~\cite{LeCun1989, LeCun1998, AlexNet} is well suited for both of these properties. Its locality and hierarchy of scales match this geometry, from line slopes resolved within a single receptive field to line spacings of a few tens of pixels, which approach the receptive field and are completed by the attention layers in the set encoder. Convolution uses the same kernels at every position, so each repetition of the honeycomb pattern trains them. A CNN $\varphi$ with weights shared across all cuts processes each cut independently and learns recurring features, such as charge-transition lines and triple points, from every cut,  reducing the training data needed. Across all experiments, we use six convolutional layers with $3\times3$ kernels, each followed by batch normalisation and a ReLU~\cite{BN, ReLU}. Their channel numbers grow from 32 to 512, while four stride-2 layers reduce a $128\times128$ cut to an $8\times8$ feature map. The map of cut $b$ is read as a set of $P = 64$ patch tokens $f_{b,s} \in \mathbb{R}^{512}$, $s = 1, \dots, P$, one per grid cell. We add a fixed two-dimensional sinusoidal encoding $g_s \in \mathbb{R}^{512}$~\cite{Vaswani, ImageTransformer} to each patch token, which preserves the token's position within the cut.

\paragraph{Gate-voltage context and tokenisation.} An image alone does not show how its cut was recorded. For example, different gate pairs can create similar honeycomb patterns, and since every cut is resized to the same $128\times128$ grid but may span a different simulated voltage window, the same physical feature, such as the spacing between two transition lines, can cover a different number of pixels in each cut. To capture this information, each cut is accompanied by a context vector $c_b \in \mathbb{R}^{d_\mathrm{ctx}}$ that records the voltage window along both scan axes and the spanning vectors of the scan plane in gate space (Sec.~\ref{sec:methods}). The window restores the voltage scale, and the spanning vectors indicate which gates were swept and, hence, which matrix elements a cut constrains. A small context MLP $\psi$ embeds this vector, and a `fusion' MLP $\chi$ concatenates the embedding with every position-encoded patch feature of the cut and maps to the token width $d = 256$:
\begin{equation}
u_{b,s} = \chi\big(\big[\, f_{b,s} + g_s \,|\, \psi(c_b) \,\big]\big) \in \mathbb{R}^{d} .
\label{eq:token}
\end{equation}
Concatenation followed by a nonlinear network lets image features and gate settings interact, so that the same visual feature can be read differently depending on how its cut was acquired. Fusing the context into every token before tokens of different cuts interact ensures that each token carries both the scale and the identity of its measurement.

\paragraph{Set encoder.} Because of cross-talk, and because the transitions of a given dot appear in every cut that sweeps its plunger gate, features from different cuts must interact. To this end, the $B \cdot P$ tokens of all cuts of a device, 192 for the $B = 3$ cuts of the three-dot systems we mainly consider, are gathered into one set $U = \{u_{b,s}\}$. We let the tokens interact through self-attention, which acts as message passing on a fully connected graph whose edge weights are learned from the tokens’ content~\cite{battaglia_relational_2018}. Since the set elements are patches rather than whole cuts, a token near a triple point in one cut can exchange information with the corresponding feature in another. Specifically, the tokens are processed jointly by $L = 4$ induced set-attention blocks (ISAB) of the Set Transformer~\cite{lee_set_2019}, which return the set tokens $h \in \mathbb{R}^{BP \times d}$. Each ISAB is built from the multi-head attention block $\mathrm{MAB}(Q, Z)$, in which the queries $Q$ attend to the keys and values $Z$ (App.~\ref{app:arch}), and routes the interaction through $n_\mathrm{I} = 32$ learnable inducing points $I$,
\begin{equation}
    \mathrm{ISAB}(U) = \mathrm{MAB}\big(U,\, \mathrm{MAB}(I,U)\big)\,,
\label{eq:isab}
\end{equation}
which first summarise the whole token set and are then read by every token. Any two tokens, especially those from different cuts, communicate within two attention steps. ISAB reduces the cost of full self-attention from $\mathcal{O}\big((BP)^2 d\big)$ to $\mathcal{O}(n_\mathrm{I} BPd)$, which matters for larger arrays (App.~\ref{app:arch}).

\paragraph{Query-based matrix decoders.} We keep the set of tokens $h$ in full instead of pooling it because each matrix element relates to unique geometric features in the cuts. For example, in cuts sweeping gates $i$ and $j$, $\alpha_{ij}$ controls the tilt, $E_{c,ij}$ the segment length, and $t_{c,ij}$ the curvature at triple points (see Sec.~\ref{sec:bg_picture}). Each matrix element is determined primarily by the cuts where its gates were swept and specific regions within those cuts. Therefore, we predict each element using a separate query that weights the most relevant tokens according to their gate settings. The shared parts of QuDSeT reflect that all three quantities derive from the same device geometry, and the separate decoders reflect that each depends on different features of the cuts. Dot $i$ is identified by a fixed sinusoidal encoding $p_i$ of its index~\cite{Vaswani}. Because the dot layout is fixed, the index labels the same physical dot across devices; replacing it with normalised dot positions left the in-distribution performance unchanged (3L-N0-PE2D, Table~\ref{tab:3L_multiseed}). Element $(i,j)$ forms the query $q_{ij} = W_\mathrm{e}[\,p_i \,|\, p_j\,]$, or $q_i = W_\mathrm{n} p_i$ on the diagonal. The query reads the set tokens through an MAB of the form~(\ref{eq:MAB}), and a read-out MLP returns the entry,
\begin{align}
\hat{Y}_{ij} &= \mathrm{MLP}_\mathrm{e}\big(\big[\, \mathrm{MAB}(q_{ij}, h) \,|\, p_i \,|\, p_j \,\big]\big), \label{eq:y_ij}\\
\hat{Y}_{ii} &= \mathrm{MLP}_\mathrm{n}\big(\big[\, \mathrm{MAB}(q_i, h) \,|\, p_i \,\big]\big). \label{eq:y_ii}
\end{align}
For the symmetric $\Ec$ and $t_c$, only the pairs $i<j$ are queried and then mirrored, so that their symmetries hold exactly; $t_c$, which has no self-coupling, also has no diagonal branch. All off-diagonal elements of $\alpha$ are queried, and the ordered pair $[\,p_i \,|\, p_j\,]$ separates $\alpha_{ij}$, the response of dot $i$ to gate $j$, from $\alpha_{ji}$.

Taken together, QuDSeT builds the problem’s symmetries into its architecture instead of learning them from data. The permutation symmetry is respected at every level: the shared CNN maps every cut by the same function, the context labels each cut by its physical content rather than by its position in the input, and every set-attention block is permutation-equivariant. Since each read-out averages over $h$ with a query independent of the set, the predictions are exactly invariant to the order of the cuts, completing Eq.~\eqref{eq:perm_inv}. The symmetries of $\mathbf{E}_c$ and $t_c$ are likewise imposed exactly. Finally, no weight depends on the number of cuts, which enters only through the size of the token set, so the same network accepts a variable number of CSDs per device.

\paragraph{Comparison with other approaches.} QuDSeT differs from common alternatives in how it combines the cuts and reads out the matrices. In the set encoder, we use self-attention rather than Deep Sets~\cite{zaheer_deep_2017}, which would combine the cuts only after summarising each in isolation, or a graph neural network~\cite{battaglia_relational_2018, Gilmer2017, Velickovic2018} with fixed edges, which would require specifying in advance which patches are related. On the output side, splitting QuDSeT into an encoder and query-based decoders decouples the read-out from the number of dots. A dense regression head would tie its output layer to a single $N$. Pooling into a single device vector by PMA~\cite{lee_set_2019} would force all elements through a fixed-size bottleneck while their number grows quadratically with $N$. The query-based and the pooled read-outs reach comparable accuracy on our three-dot devices (Table~\ref{tab:3L_multiseed}, App.~\ref{app:abl_res}). We expect them to differ mainly where a single summary becomes limiting, for example, for larger arrays or datasets that mix several system types.

\subsection{Training}
\label{sec:training}
\paragraph{Multi-tasking.} All three quantities are learned simultaneously. For each task $\tau \in \{\mathbf{E}_c, t_c, \alpha\}$, the $D_\tau$ predicted components $\hat{y}^{(m)}_{\tau,a}$ of device $m$ are compared with the targets $y^{(m)}_{\tau,a}$ through the mean squared error over the $M = 32$ devices of a minibatch,
\begin{equation}
L_\tau = \frac{1}{M D_\tau} \sum_{m=1}^{M} \sum_{a=1}^{D_\tau} \big(\hat{y}^{(m)}_{\tau,a} - y^{(m)}_{\tau,a}\big)^2 ,
\label{eq:loss}
\end{equation}
so each query receives its own error signal. The total objective is the weighted sum $L = \sum_\tau w_\tau L_\tau$, where $w_\tau$ are adaptive weights determined by GradNorm~\cite{Chen2018} to balance the gradient each task exerts on the shared parameters (see App.~\ref{app:arch} for details). The network uses AdamW with a base learning rate of $5 \times 10^{-4}$ and applies discriminative rates across modules. Training uses a linear warmup followed by cosine decay. We split the $40\,000$ simulated devices once into fixed sets based on a random seed: 10\% of the devices (4000) form the test set, 15\% of the remainder (5400 devices, 13.5\% of the total) form the validation set, and the remaining $30\,600$ devices (76.5\%) form the training set.

\paragraph{Metrics.} We evaluate the trained checkpoint on the test set. For each predicted matrix element, i.e., for each component $a$ of each task $\tau$, we report the coefficient of determination over the test devices $m$,
\begin{equation}
R^2_{\tau,a} = 1 - \frac{\sum_{m} \bigl(\hat{y}^{(m)}_{\tau,a} - y^{(m)}_{\tau,a}\bigr)^2}{\sum_{m} \bigl(y^{(m)}_{\tau,a} - \bar{y}_{\tau,a}\bigr)^2} ,
\label{eq:r2}
\end{equation}
where $\bar{y}_{\tau,a}$ is the test-set mean of that element. A value $R^2 = 1$ corresponds to a perfect prediction, $R^2 = 0$ to always predicting the test-set mean, and negative values to predictions worse than that guess. Because $R^2$ is unaffected by the affine standardisation, it can be computed in either space. For $\tc$, which is trained on $\log(1+\tc/\mathrm{meV})$, the test-set $R^2$ is computed in that space; since $\tc\ll1$~meV the transform is nearly linear, and $R^2$ computed in meV differs by less than $0.01$. We also report the median over the test devices of the relative error $|\hat{y}^{(m)}_{\tau,a} - y^{(m)}_{\tau,a}|/|y^{(m)}_{\tau,a}|$, computed after undoing the standardisation. For each task as a whole, we give the mean squared error (MSE) and the mean absolute error (MAE) over all $D_\tau$ components and test devices, computed in physical units after undoing the standardisation (for $\tc$ in meV rather than in $\log(1+\tc)$). They are therefore dominated by the largest elements, the self charging energies and the diagonal lever arms. The MAE, which averages absolute rather than squared deviations, is less sensitive to outliers.

\section{Results}
\label{sec:results}
We first ask how the network builds its prediction from the cuts of a three-dot device (Sec.~\ref{sec:res_cuts}). We then move to a larger array of a size and shape that the network has never seen (Sec.~\ref{sec:res_generalize}), and to noisy and sparsely sampled CSDs (Sec.~\ref{sec:res_noise}). We then build virtual gates from the predicted lever arms (Sec.~\ref{sec:res_virt}). Section~\ref{sec:res_benchmark} compares our results with existing methods and with a baseline that reads one CSD at a time.

\subsection{Accuracy and fusion across cuts}
\label{sec:res_cuts}\label{sec:res_multitask}
\begin{figure}[htb!]
  \includegraphics[width=\columnwidth]{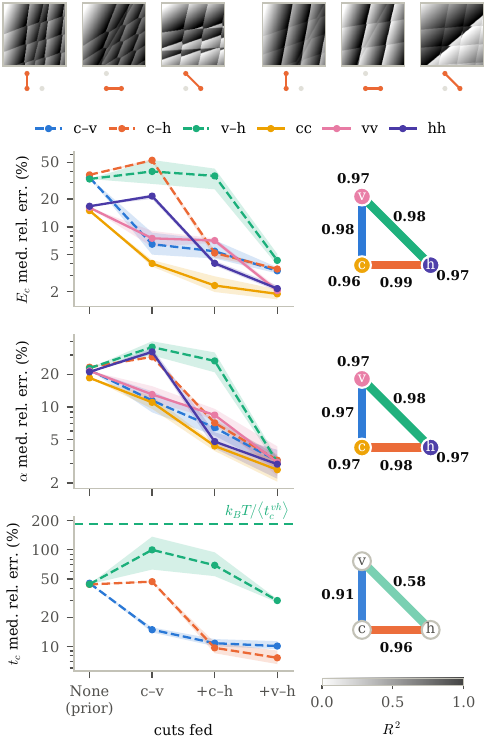}
  \caption{\textbf{Sequential use of cuts, and per-element accuracy.} QuDSeT-3L on 1000 test devices from its training distribution (resolution $128$--$200$, variable number of diamonds), averaged over three training seeds. \textit{Top:} the three cuts c--v, c--h and v--h of two test devices. The icon below each marks the swept pair on the L. \textit{Left:} median relative error $|\hat y - y|/|y|$ over the devices of every matrix element (log scale) as cuts are added: None (prior; no cut, the test-set mean of each element), c--v alone, then c--h, then v--h; line: seed mean, band: range over seeds. Dashed: off-diagonal elements c--v, c--h, v--h ($\alpha$: both directions averaged); solid: diagonal elements cc, vv, hh. \textit{Right:} $R^2$ of every predicted matrix element with all three cuts, placed where it lives on the L: diagonal elements on the dots, off-diagonal elements on the connecting edges. For the non-symmetric $\alpha$, the edge is averaged. Each element has the colour of its line on the left, faded toward white as $R^2$ drops (gray bar).}
  \label{fig:cuts_glyph}
\end{figure}

As the input is a set, the same network can be given any subset of the cuts in sequence, allowing us to observe the improvement in prediction accuracy as more information is added. We feed the cuts of each test device one at a time, c--v, then c--h, then v--h, and follow the error of every matrix element (Fig.~\ref{fig:cuts_glyph}, left). The starting point, labelled None, is the best guess without any measurement: the test-set mean of each element. Its median relative error, 15--40\% for $\Ec$ and $\bm\alpha$, reflects the spread of the data distribution (Table~\ref{tab:target_stats}).

Providing only the first cut, c--v, is already sufficient to recover the elements of the dots it sweeps, with $R^2=0.93$ for $E_{c,cv}$, $0.79$ for $\alpha_{cv}$ and $0.89$ for $t_{cv}$. The elements that involve dot h, however, become worse than the None guess. Trained only on complete sets, the network never learned to express a lack of information and fills the missing arm with a mirror copy of the first one. This changes with the second cut, c--h, in which dot v appears only through cross-talk. Not only can the network now predict the elements of the c--h pair, but it also refines the self terms of dot v, which it does not sweep. While the gain is moderate for a typical device (median relative error of $E_{c,vv}$ from $7.4\%$ to $7.1\%$), the rise of the $R^2$ of $E_{c,vv}$ ($\alpha_{vv}$) from $0.67$ ($0.64$) to $0.75$ ($0.77$) shows that the refinement is effective for the devices with large errors. With the third cut, v--h, the network recovers every element of $\Ec$ and $\bm\alpha$ with $R^2=0.96$--$0.99$ (Fig.~\ref{fig:cuts_glyph}, right). The nearest-neighbour tunnel couplings reach $R^2=0.92$ (c--v) and $0.96$ (c--h). The limited accuracy for the next-nearest coupling $t_{vh}$ ($R^2=0.58$), the typical value of which lies below the thermal energy, indicates that the network reads $\tc$ from the curvature of the triple points, which thermal broadening washes out at this scale. The next-nearest coupling is also the least relevant one in practice, since two-qubit gates use nearest-neighbour exchange.

\subsection{Zero-shot reconstruction of a five-dot array}
\label{sec:res_generalize}
Since the network reads three-dot sub-systems, it can be applied to a larger array by tiling it with overlapping patches. We test this on a five-dot array that the network has never seen, with QuDSeT-4IL, trained on the L- and I-shaped sub-systems of four-dot devices (Table~\ref{tab:datasets}). We cover the array with its five L-shaped triples and its I-shaped row (Fig.~\ref{fig:concept}d), pass each patch, three CSDs with the shared sensor, through the network, and map the prediction back onto the array by the slot order. Each patch keeps the context of a three-dot device, since its cuts sweep only its own three plungers. If an element is predicted by multiple patches, we average them and keep their spread.

The merged prediction covers every pair of dots except $(2,0)$--$(0,1)$, which share no patch. For the other elements the mean $R^2$ is $0.92$ for $\Ec$ (14 elements), $0.95$ for $\bm\alpha$ (23) and $0.63$ for $\tc$, dominated by the next-nearest couplings (see Sec.~\ref{sec:res_cuts} for the reason). Besides that, the biggest errors can be found in the self charging energies in the centre column $(1,0)$, $(1,1)$, which drop to $0.87$ and $0.81$. This coincides with the translated and rotated L patches, which lose most on the self charging energies ($0.76$--$0.77$, against $0.96$ for the in-distribution four-dot control). Their new position relative to the sensor changes the shape of the sensor signal, which sets the absolute energy scale. However, as expected, the modified energy scale does not affect the lever arms, which remain accurate in every patch ($R^2\geq0.97$). Parity plots for every patch are shown in App.~\ref{app:gen_subsystems}.

We also tested whether overlapping patches can serve as a measure of uncertainty. The spread of the predictions of overlapping patches correlates with the error (Spearman $\rho=0.63$ for $\Ec$, $0.40$ for $\bm\alpha$, $0.44$ for $\tc$), but it underestimates it. The median error is $1.4$--$1.7$ times the median spread. This may be because only a few patches are available for each element (at most five, usually fewer).

\begin{figure}[htb!]
  \includegraphics[width=\columnwidth]{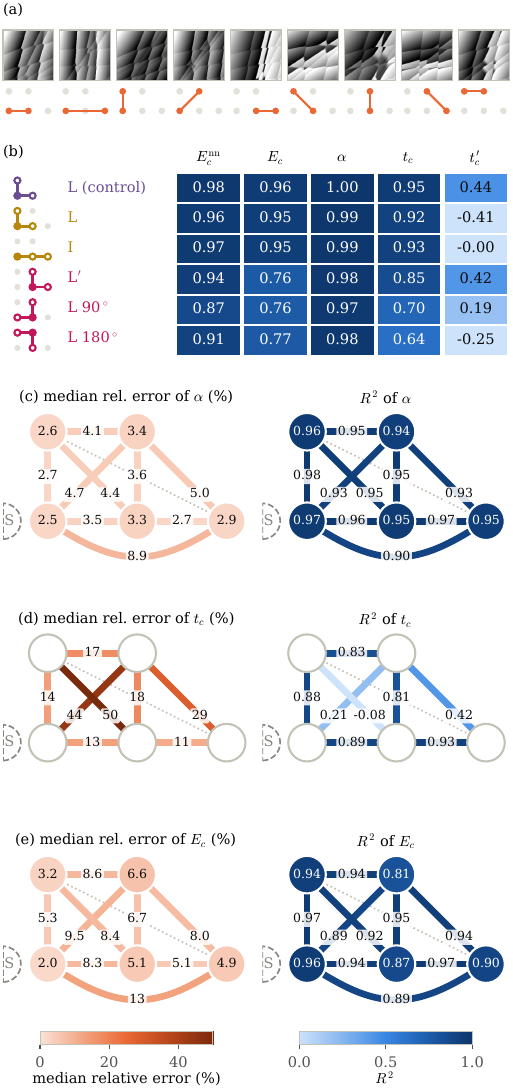}
  \caption{\textbf{Zero-shot five-dot reconstruction from three-dot patches.} (a)~The nine CSDs of one device, one per predicted gate pair. (b)~$R^2$ per patch and element group: L (control) is in distribution; L and I differ only in the number of surrounding dots; L$'$, L $90^\circ$ and L $180^\circ$ also sit at an unseen position relative to the sensor. $E_c^{\rm nn}$/$E_c$: mutual/self charging energies, $t_c$/$t_c'$: nearest/next-nearest couplings. (c--e)~Median relative error and $R^2$ per element of the merged prediction. 2000 test devices.}
  \label{fig:gen_graph}
\end{figure}

\subsection{Noisy and sparse measurements}
\label{sec:res_noise}\label{sec:results_real}\label{sec:res_masked}
The previous sections showed how the network operates in noise-free simulation. Real measurements, however, are noisy and often sparse. We test both limits separately, each with a network trained on CSDs of the same kind: QuDSeT-3L-N2 on noisy CSDs and QuDSeT-3L-mask on sparsely sampled ones. The noise levels, and how much of the transition lines survives at each, are characterised in App.~\ref{app:noise}.

\begin{figure}[htb!]
  \includegraphics[width=\columnwidth]{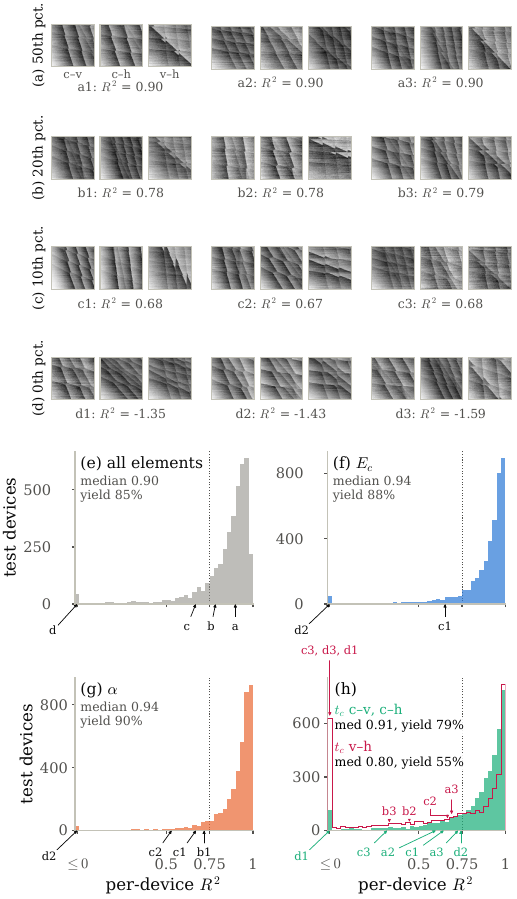}
  \caption{\textbf{Prediction from noisy CSDs.} QuDSeT-3L-N2, trained and tested on N2 noise, held-out test split. \textit{(a)--(d):} the three noisy cuts c--v, c--h, v--h (overlapping, back to front) as fed to the model for three test devices each (typical noise level) at the 50th (a), 20th (b), 10th (c) and 0th (d, worst) percentile of the per-device $R^2$ over all 18 elements. \textit{(e)--(h):} per-device $R^2$ over the 4000 test devices for all 18 elements, the 6 $\Ec$ and 9 $\alpha$ elements, and $\tc$: nearest-neighbour couplings (c--v, c--h; filled) and next-nearest (v--h; outline). Per-device $R^2$: Eq.~\eqref{eq:r2} for a single device, with the sums over the elements $e$ of the group instead of over the devices, $R^2 = 1-\sum_e(\hat z_e-z_e)^2/\sum_e \mathrm{Var}(z_e)$, where $z_e$ are the standardised targets and $\mathrm{Var}(z_e)$ their test-set variance. For a single element, its mean over the devices is the test-set $R^2$. Devices with $R^2\le0$ are collected in the leftmost bin (count axis linear). Dotted: $R^2=0.75$; yield: fraction of devices above it. Arrows mark the devices of classes a--d.}
  \label{fig:noisy}
\end{figure}

The N2 CSDs include fast and slow charge noise on the sensor-dot potential with rms amplitudes of $1~\mu$eV, which lowers the visibility of the transition lines to $0.80$ (Fig.~\ref{fig:noisy}a--d). At this level of noise, $85\%$ of the devices reach a per-device $R^2>0.75$, and only $1\%$ of the devices fail ($R^2\le0$; Fig.~\ref{fig:noisy}e--h). The few failures occur, for example, when one cut shows no clear honeycomb (Fig.~\ref{fig:noisy}d). On top of that,  the most affected elements are the self charging energies and lever arms ($R^2\approx0.8$--$0.9$, from $\approx0.98$ without noise) and the nearest-neighbour $t_c$ ($R^2 = 0.8$, from $0.94$ without noise). As expected, they are sensitive to the charge noise on the sensor, which blurs the gradient of the sensor signal ($E_c$, $\bm\alpha$) and the curvature at the triple points ($t_c$). The geometry of the device, however, is still well captured by the network. This is evidenced by the ratios $E_{c,ii}/\alpha_{ii}$ and $\alpha_{ij}/\alpha_{ii}$, which are still predicted with $R^2\geq0.94$.

Another experimentally relevant limit is sparse sampling, which speeds up the measurement. It has been shown that a diffusion model can reconstruct a full CSD from a fraction of its pixels~\cite{hernandes2026reconstructing}. We show that without full reconstruction a network trained on such sparse data can already extract the features relevant for tuning. QuDSeT-3L-mask is trained and tested on CSDs of which only every third pixel in each direction is kept, about $11\%$ of the image.

\begin{figure}[htb!]
  \includegraphics[width=\columnwidth]{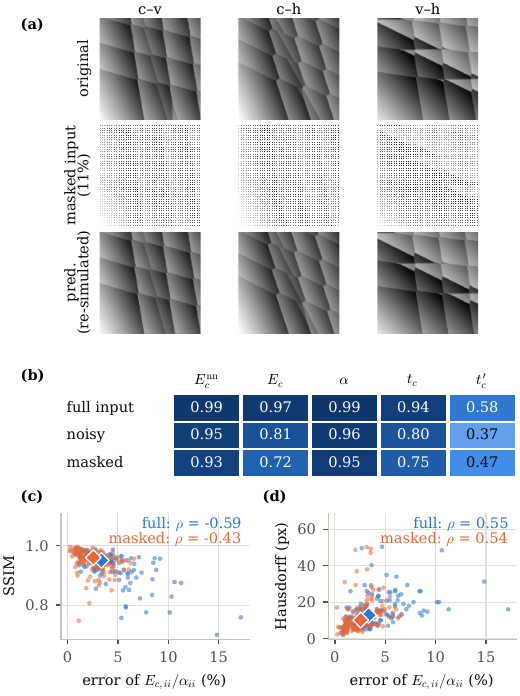}
  \caption{\textbf{Reconstruction from masked data.} (a)~One held-out device, one column per cut: original CSD, masked input (every third pixel in each direction kept, $11\%$; removed pixels white) and the CSD re-simulated from the masked network's prediction. (b)~$R^2$ for full input (QuDSeT-3L), noisy input (Fig.~\ref{fig:noisy}) and masked input (QuDSeT-3L-mask), on 1000 held-out devices (noisy: its own test split of 4000), computed over all elements of a group together: mutual charging energies of nearest neighbours ($E_c^{\rm nn}$), self charging energies ($E_c$), all lever arms ($\alpha$), nearest-neighbour ($\tc$) and next-nearest ($\tc'$) tunnel couplings. Pooling also counts the spread between the elements of a group, which raises $R^2$ for $\alpha$ (diagonal $\approx0.10$, off-diagonal $\approx0.03$) above its per-element values. (c),~(d)~SSIM and Hausdorff distance between the re-simulated and the original CSDs against the error of the charging voltage $E_{c,ii}/\alpha_{ii}$, one point per cut (50 held-out devices), with Spearman $\rho$; diamonds: medians. }
  \label{fig:masked}
\end{figure}

Since the sparse data can be seen as a form of noise, the resulting performance is expected to be similar to the noisy case. As Fig.~\ref{fig:masked}b shows, on the 1000 held-out devices, subsampling leaves nearest-neighbour mutual $\Ec$ accurate ($R^2 \approx 0.93$ vs 0.99 for full input), while self $\Ec$ and nearest-neighbour $t_c$ drop most ($R^2 \approx 0.72$ and 0.75); the lever arms reach $R^2 \approx 0.95$ only when pooled over all nine elements, and $\approx0.8$ per element. Confirming the expectation, the ratios survive ($R^2\geq0.97$ for $E_{c,ii}/\alpha_{ii}$ and $\alpha_{ij}/\alpha_{ii}$ on the 50 devices of Fig.~\ref{fig:masked}c,d). Subsampling thus removes the absolute energy scale but not the geometry, as expected if the scale is read from features only a few pixels wide.

Another test is to close the loop and compare the original CSDs with those re-simulated from the masked network's prediction. The predicted $\Ec$, $\bm\alpha$ and $\tc$ are converted back to capacitances, QDarts re-simulates the three CSDs at the stored gate offset, and the result is compared with the full ground-truth CSDs (Fig.~\ref{fig:masked}a). The re-simulated CSDs reproduce the transition pattern. Their median structural similarity (SSIM) with the ground truth is $0.96$ for the masked network and $0.95$ for the full one, and the median Hausdorff distance between their transition lines is $10.1$ and $12.7$~px. The pixel agreement is negatively correlated with the error of the charging voltage $\Delta v_i\propto E_{c,ii}/\alpha_{ii}$ (Fig.~\ref{fig:masked}c,d), the ratio that sets the spacing of the lines.

\subsection{Gate virtualisation}
\label{sec:res_virt}
\begin{figure}[htb!]
  \includegraphics[width=\columnwidth]{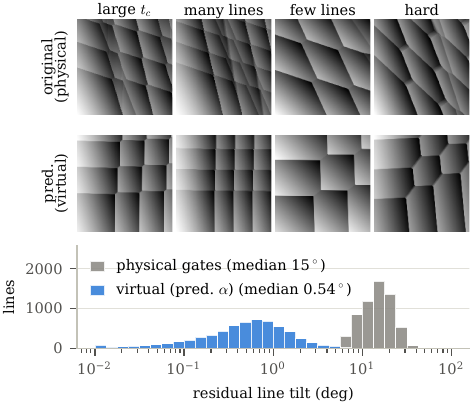}
  \caption{\textbf{Virtualisation with predicted lever arms.} Top: the c--v CSD of four held-out devices scanned along the physical plunger gates and along virtual gates built from the predicted lever arms. The devices are taken from the 30\% with the strongest mutual charging energy and have the largest $\tc$, the most and the fewest transition lines, and the largest residual tilt (hard). Bottom: residual tilt of the transition lines (lines of the first swept dot from vertical, of the second from horizontal) for 1000 test devices $\times$ 3 cuts, computed from the true lever arms. Network: QuDSeT-3L.}
  \label{fig:virt}
\end{figure}

The main use of the lever arms in tuning is to build virtual gates, which control the electrochemical potential of one dot without moving the others~\cite{volk_loading_2019}. From the predicted $\hat{\bm\alpha}$ we define the virtual axis of dot $k$ as
\begin{equation}
  \bm u_k = \hat\alpha_{kk}\,\hat{\bm\alpha}^{-1}\bm e_k ,
  \label{eq:virt}
\end{equation}
the $k$-th column of $\hat{\bm\alpha}^{-1}$ scaled by $\hat\alpha_{kk}$. For $\hat{\bm\alpha}=\bm\alpha$, a step $\delta$ along $\bm u_k$ changes only $\mu_k$, by $-|e|\alpha_{kk}\delta$ (Eq.~\eqref{eq:mu}), as much as the same step of plunger $k$ alone. These axes do not change when the lever arms onto one dot, a row of $\hat{\bm\alpha}$, are multiplied by a common factor. They depend only on the relative lever arms $\hat\alpha_{ij}/\hat\alpha_{ii}$, the most robust part of the prediction, so the scale error found above does not matter here. With the true $\bm\alpha$, these axes would remove the gate cross-talk exactly: the lines of the two swept dots would be vertical and horizontal, and the potential of the third dot would not change across the scan. We scan the \emph{true} device along the axes built from the prediction and measure the residual tilt of its lines. Over 1000 held-out devices and their three cuts, the median tilt drops from $15^\circ$ on the physical gates to $0.54^\circ$ on the virtual ones, with 90\% of the lines below $1.7^\circ$ (Fig.~\ref{fig:virt}, bottom; $0.50^\circ$ averaged over three training seeds, Table~\ref{tab:benchmark}). With N2 noise the median tilt is $0.61^\circ$, almost unchanged, as expected from the robust ratios. The interdot segments remain, since they come from the mutual charging energies, which virtual gates do not remove (Sec.~\ref{sec:bg_opt}).

\subsection{Comparison with other methods}
\label{sec:res_benchmark}
No shared benchmark exists for parameter extraction from CSDs, and the closest methods, TRACS~\cite{marchand2025end} and MAViS~\cite{PhysRevX.15.021034}, solve different tasks on experimental data. Neither the code nor the trained weights of TRACS and MAViS are public, so they cannot be rerun on our data. Nevertheless, our results can be compared using the quantities reported in those works, and by running a baseline on our own test set. Table~\ref{tab:benchmark} and App.~\ref{app:benchmark} show the comparison of the median error of the relative lever arm and the median residual tilt after virtualisation.

On the test sets the median error is $0.008$ ($0.010$ with N2 noise), below the values reported for TRACS and MAViS, though those are measured on experimental devices. The per-CSD line-fit baseline, which reads the line slopes from one CSD at a time by image processing (App.~\ref{app:benchmark}), gives $0.014$ ($0.095$ with N2) on a subset of 200 devices, where the network gives $0.0094$ ($0.0112$), so the network, which reads the three CSDs jointly, is $1.5$--$9$ times more accurate and far more robust to noise. The baseline also has a heavy tail. The 90th percentile of its error is $1.15$ ($1.56$), against $0.028$ ($0.031$) for the network, and it returns no estimate for $6.2\%$ of the cuts ($16\%$ of the devices) on N0 and $7.3\%$ ($20\%$) on N2. The network always returns an estimate, which over all parameters fails at only $1\%$ of the noisy devices ($R^2\le0$, Fig.~\ref{fig:noisy}).

\begin{table*}[t]
  \centering
  \small
  \begin{tabular}{@{}lllllll@{}}
  \toprule
  Method & Data & Input & Train data & $|\hat r_{ij}-r_{ij}|$ & Tilt & $\tc$ \\
  \midrule
  TRACS~\cite{marchand2025end} & sim / exp & 1 CSD & $5\times10^5$ CSDs & $0.022$ / $0.015$--$0.039^\dagger$ & -- & no \\
  MAViS~\cite{PhysRevX.15.021034} & exp, 10 dots & many sequential CSDs & QFlow sim. & $\approx0.03^\ddagger$ & -- & empirical \\
  Per-CSD line fit (ours), N0 & sim & 1 CSD & none & $0.014^\P$ & $1.9^\circ$ & no \\
  Per-CSD line fit (ours), N2 & sim, noisy & 1 CSD & none & $0.095^\P$ & $10.2^\circ$ & no \\
  QuDSeT-3L (N0) & sim & set of 3 & $9.2\times10^4$ CSDs & $0.008$ & $0.50^\circ$ & yes \\
  QuDSeT-3L-N2 & sim, noisy & set of 3 & $9.2\times10^4$ CSDs & $0.010$ & $0.61^\circ$ & yes \\
  \bottomrule
  \end{tabular}
  \caption{Comparison with existing methods. $|\hat r_{ij}-r_{ij}|$: median error of the relative lever arm $r_{ij}=\alpha_{ij}/\alpha_{ii}$ (line slope); tilt: median residual line tilt after virtualising with the predicted lever arms ($15^\circ$ without virtualisation). TRACS and MAViS are measured on experimental devices, so their rows indicate rather than measure the gain. Definitions and test sets in App.~\ref{app:benchmark}. $^\dagger$Simulated test set / experimental devices, as reported in Ref.~\cite{marchand2025end}. $^\ddagger$Spread of the correction matrices over refinement rounds, for barrier-to-plunger rather than plunger virtualisation; not directly comparable with the slope error. $^\P$Median over the devices of a $200$-device subset for which all three cuts were fitted.}
  \label{tab:benchmark}
\end{table*}

\section{Discussion}
\label{sec:discussion}

\paragraph{Fusion of information across cuts.} For the simulated devices, we have observed limited fusion of information across cuts, i.e.\ the model can refine the parameters of a dot that is not swept, but the prediction depends on the training data. In particular, we observe that for unswept pairs it falls back on a learned prior, which highlights the importance of training the model on incomplete or overcomplete sets. This also suggests fine-tuning the model on a faithful digital copy of the device, or on labelled experimental data, to improve its performance on real devices.

\paragraph{Line geometry and energy scale.} Section~\ref{sec:bg_opt} showed that the positions of the lines fix only ratios of the parameters, and that the common scale $\eta$ needs a ruler fixed in energy. An ablation study shows that the network has learned this split. Removing the context vector, which contains the voltage scale, lowers the lever-arm $R^2$ from $0.97$ to $0.78$, while the self charging energies and tunnel couplings remain unchanged (App.~\ref{app:abl_res}, Table~\ref{tab:3L_multiseed}). The energy scale is then most likely read from the width of the transitions and the slope of the sensor signal, which are kept constant across the training and test devices. We have demonstrated that the perturbations in the input, such as noise, subsampling and a new position relative to the sensor, hurt the quantities that carry energy scale and spare the ratios needed for tuning. For the noisy and the masked input we checked the ratios directly: $E_{c,ii}/\alpha_{ii}$ and $\alpha_{ij}/\alpha_{ii}$ stay at $R^2\geq0.94$.

\paragraph{Application to tuning.} From the application perspective, this means that the network can in principle be used to build virtual gates even on unseen devices, without known energy scale, since the ratios are robust. However, as this would require training on sufficiently large and diverse labelled datasets, we leave the experimental demonstration of this calibration to future work. Naturally the energy scale can be provided by measurements at finite bias~\cite{RevModPhys.75.1, hanson2007spins, vigneau2023probing}, or by a two-step procedure, where the network is first used to extract the ratios, and then a simple calibration is performed to fix the energy scale. To demonstrate this, we rescaled the predictions of the noisy network so that the self charging energy of dot c is exact (the upper bound of a perfect calibration). This raised the mutual charging energies from $R^2=0.93$--$0.95$ to $0.95$--$0.98$, but the self charging energies of the other dots only from $0.78$--$0.81$ to $0.84$--$0.85$, which demonstrates the principle, but also suggests that the prediction error is partly specific to each dot.

\paragraph{Scalability.} The Set Transformer is in principle ready to accept more than three dots as input, allowing inference on larger devices without patching. In the current architecture this is not possible because of the fixed size of the context vector, which should be replaced by a size-independent design.

\paragraph{Generalisation.} To show the network does not memorise the training set, we compare the scores on the training and test sets. On the noiseless data the gap between them is small for $\Ec$ and $\bm\alpha$ ($R^2=0.98$--$0.99$ against $0.97$--$0.98$) and larger for $\tc$ ($0.94$--$0.99$ against $0.80$--$0.83$), mostly because of the weak next-nearest coupling. The noisy and masked networks fit their training sets almost perfectly ($R^2\geq0.99$) but reach only $0.80$--$0.88$ on test data for $\Ec$ and $\bm\alpha$ (mean of the per-element $R^2$), suggesting that more training data and stronger regularisation could bridge the gap. Generalisation is also evidenced by the five-dot array, reconstructed without retraining from patches that are translated or rotated with respect to the sensor, which the network has never seen. Its errors follow the physics of Eq.~\eqref{eq:ci}, with ratios that survive and an energy scale that degrades, which is not consistent with memorisation.

\paragraph{Limitations.} All reported results, including the generalisation to larger devices, are on simulated devices. The simulator goes beyond the CI model, but device-specific disorder, irregular Coulomb diamonds, charge traps and non-ideal sensors are not included. Temperature and the sensor peak are the same for all devices. We assume a coarse-tuned device in the few-electron regime, so each scan window contains the first transitions and spans a few charging voltages. This is the standard output of coarse-tuning routines~\cite{PhysRevX.15.021034, schuff2026fully, marchand2025end}, and it matches the local validity of the extracted parameters. Each cut sweeps two plunger gates, although the context vector would also accept cuts along combinations of gates. We assumed the barrier gates are fixed and already tuned to a regime with non-zero tunnel couplings. While for this manuscript the network is not trained to predict the gate offset, our ablation study shows that a network trained with the offset removed from the context and added as a target reaches a test $R^2$ of $0.93$ for it, alongside $0.87$, $0.88$ and $0.67$ for $\Ec$, $\bm\alpha$ and $\tc$, which would allow placing the scan windows automatically. The weakest element is always the next-nearest tunnel coupling. At $\approx5~\mu$eV it is about half the thermal energy at the simulated temperature. This is consistent with the network reading $\tc$ from the curvature of the transitions.

\paragraph{Outlook.} The main open step is experimental data, which come without labels. A natural route is self-supervised or generative training in which the predicted parameters are used to re-simulate the input CSDs and the loss is the difference between the input and the re-simulated CSDs. Unlabelled sets of CSDs are available, for instance from automated virtualisation of large arrays~\cite{PhysRevX.15.021034} and from the Delft dataset~\cite{desnoo2025delft}. We believe our network can be used to predict the ratios of the parameters, while the energy scale is calibrated separately or fitted from the width of the transitions and the slope of the sensor signal. Finally, the learned representation of the device could serve as a world model in which model-based agents plan tuning steps~\cite{hafner_mastering_2025, Assran_2023_CVPR}.

\section{Conclusion}
\label{sec:conclusion}
We have shown that a Set Transformer, QuDSeT, can read the charging energies, lever arms and tunnel couplings of a quantum dot array from a set of charge stability diagrams in one forward pass, by utilising the correlations between the diagrams. The tunnel couplings, absent from the constant-interaction model, are read from the curvature of the transitions without per-diagram fits. A network trained on three-dot sub-systems reconstructs a five-dot array without retraining. It also tolerates noise and sparse sampling, and gives lever arms precise enough to virtualise the gates. Having shown the utility of the correlations between CSDs, the next steps are an architecture for a variable number of dots and its application to experimental data, which requires labelled experimental data or a self-supervised approach.

\begin{acknowledgments}
The authors acknowledge support from Dutch National Growth Fund (NGF) as part of the QDNL programme.
We thank Prof. Anna Dawid from Leiden University for valuable discussions and feedback. \\
This work was performed using the compute resources from the Academic Leiden Interdisciplinary Cluster Environment (ALICE) provided by Leiden University.
\end{acknowledgments}

\paragraph*{Data and code availability.} The code is available under the link: \href{https://github.com/KREFT-QS-13/QuDSeT-v1.0}{QuDSeT-GitHub}. Whereas Trained weights and datasets used in the paper are available on Zenodo: \href{https://doi.org/10.5281/zenodo.25245333}{Zendo/QuDSeT (DOI: 10.5281/zenodo.25245333)}.

\paragraph*{Use of AI tools.} We used generative AI tools (Claude Code with Claude Opus 5.5, Cursor, GitHub Copilot with MAI-Code-2-Flash, Cline) to write and review code, to write the plotting scripts that produce the figures from our simulation data, to explore candidate network architectures, and to draft and edit human-written text and review the manuscript. The research design, model choices, results, conclusions and mistakes are ours. We checked all AI-assisted code, figures and text and take full responsibility for the content. Code and data are openly available (see Data and code availability).
\newpage
\appendix

\section{Dataset generation: construction and parameter distributions}
\label{app:dataset}
\begin{figure*}[htb!]
  \includegraphics[width=\textwidth]{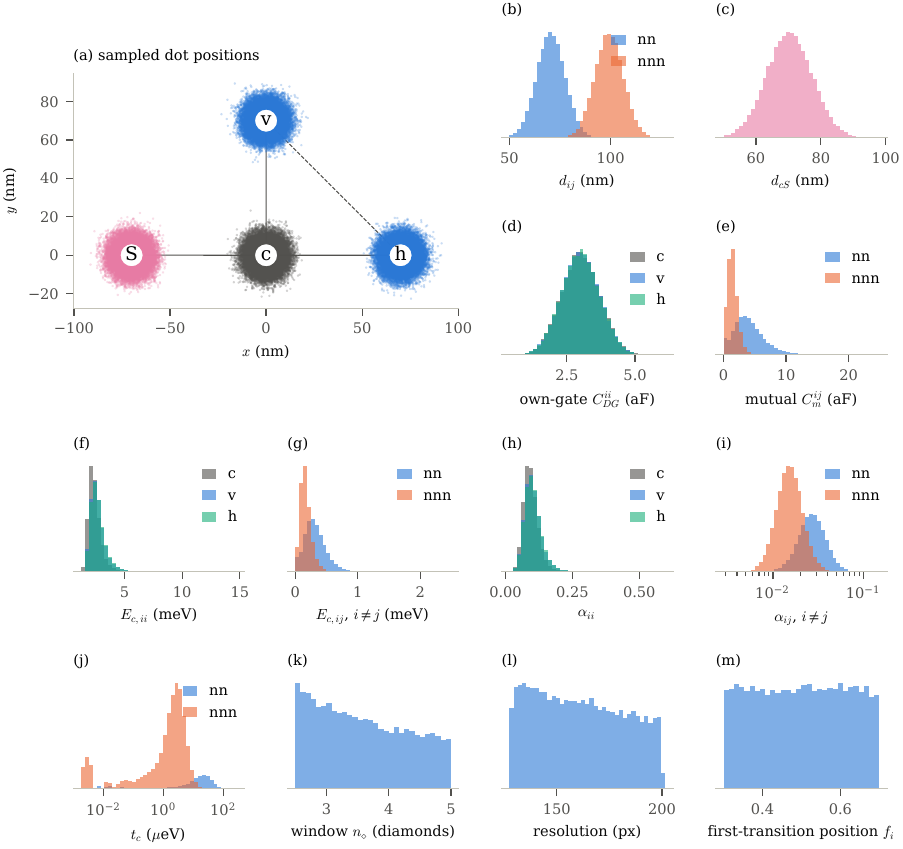}
  \caption{\textbf{Training-set distributions of the L configuration} ($45000$ devices, parameters only). (a)~Geometric construction: sampled positions of the dots $c$ (grey), $v$, $h$ (blue) and the sensor $S$ (pink) around the base lattice with pitch $d_0=70$~nm; solid lines mark nearest-neighbour pairs, the dashed line the next-nearest-neighbour pair. (b,c)~Inter-dot and dot--sensor distances; the lower tails are cut by $d_{\min}=50$~nm. (d,e)~Own-gate and mutual capacitances. (f--j)~Targets: diagonal and off-diagonal charging energies $\Ec$, diagonal and off-diagonal lever arms $\alpha$, and tunnel couplings $\tc$ (logarithmic axes for $\alpha_{ij}$ and $\tc$); nearest-neighbour (nn) pairs in blue, next-nearest (nnn) in orange; diagonal elements are shown per dot. (k--m)~Scan-window sampling: number of diamonds, resolution, and the position $f_i$ of the first transition inside the frame.}
  \label{fig:dataset_hist}
\end{figure*}

We now describe the procedure of sampling the devices. Every training device is drawn in three steps: (i)~a geometry, (ii)~the capacitance and tunnel-coupling matrices derived from it, and (iii)~the scan windows of the CSD cuts. Steps (i)--(ii) are used to fix the targets $(\alpha,\Ec,\tc)$, and step (iii) decides which part of the device the images show. We describe here the L configuration (dots $c$, $v$, $h$ and the sensor $S$); the I and the larger arrays use exactly the same rules with a different base lattice, and the additional pairs they contain are the next-nearest (nnn) analogue of the $v$--$h$ pair below. Table~\ref{tab:gen_params_full} lists the parameters and Fig.~\ref{fig:dataset_hist} shows the resulting distributions for $45000$ devices.

\paragraph{Geometric construction.} The dots sit on the sites $\bm{b}_k$ of a base lattice in units of the nominal pitch $d_0$ (Fig.~\ref{fig:dataset_hist}a): $\bm{b}_c=(0,0)$, $\bm{b}_v=(0,1)$, $\bm{b}_h=(1,0)$, and the sensor on the opposite side of the corner, $\bm{b}_S=(-1,0)$. We model device specific scatter through independent Gaussian displacements of every site,
\begin{equation}
  \bm{r}_k = d_0\,\bm{b}_k + \bm{\xi}_k,\qquad \bm{\xi}_k\sim\mathcal{N}\!\left(0,\sigma_r^2\mathbb{1}_2\right),
\end{equation}
with $d_0=70$~nm and $\sigma_r=5$~nm, and the inter-dot distances are $d_{kl}=\lVert\bm{r}_k-\bm{r}_l\rVert$. A realization is kept only if all pairs satisfy $d_{kl}\ge d_{\min}=50$~nm. This truncates the lower tails of the distance histograms (Fig.~\ref{fig:dataset_hist}b,c). The resulting nearest-neighbour distances ($c$--$v$, $c$--$h$, $c$--$S$) have mean $70$~nm and standard deviation $7$~nm; the next-nearest $v$--$h$ distance is $\approx\sqrt2\,d_0\approx 99$~nm with the same spread.

\paragraph{Capacitances.} All capacitances below are drawn independently per device (Gaussians truncated at zero), and all except the sensor self-capacitance are then multiplied by a measurement-like jitter $(1+\varepsilon)$, $\varepsilon\sim\mathcal{N}(0,\sigma_C^2)$, $\sigma_C=0.03$.
\begin{itemize}
\item \emph{Own-gate capacitance}, $C_{DG}^{ii}\sim\mathcal{N}(3,0.7^2)$~aF for the dots and $\mathcal{N}(5,1^2)$~aF for the sensor.
\item \emph{Cross-talk}, a geometric copy of the dot's own gate capacitance,
  \begin{equation}
    C_{DG}^{ij}=C_{DG}^{ii}\left(\frac{\ell^2}{\ell^2+d_{ij}^2}\right)^{3/2},\qquad \ell=50~\text{nm},\ i\neq j,
  \end{equation}
  using the dot--dot distance as a proxy for the dot--gate distance.
\item \emph{Mutual capacitance} between dots $i\neq j$, with a $1/d^3$ screened falloff,
  \begin{equation}
    C_m^{ij}\sim\mathcal{N}\!\left(\mu_0\,\rho_{ij},\ \sigma_0^2\rho_{ij}^2\right),\qquad \rho_{ij}=(d_0/d_{ij})^3,
  \end{equation}
  with $(\mu_0,\sigma_0)=(4,2)$~aF for dot--dot and $(1.5,0.5)$~aF for dot--sensor pairs.
\item \emph{Self capacitance} $C_0\sim\mathcal{N}(22,6.5^2)$~aF for the dots and $\mathcal{N}(1000,100^2)$~aF for the sensor.
\end{itemize}
The Maxwell matrix is assembled as
\begin{equation}
  (\mathbf{C}_{DD})_{ii}=C_0^{i}+\sum_{g}C_{DG}^{ig}+\sum_{j\neq i}C_m^{ij},\qquad (\mathbf{C}_{DD})_{ij}=-C_m^{ij},
\end{equation}
from which the charging-energy matrix and the lever arms follow, $\Ec=\tfrac{e^2}{2}\mathbf{C}_{DD}^{-1}$ (in meV) and $\bm{\alpha}=\mathbf{C}_{DD}^{-1}\mathbf{C}_{DG}$ (Eq.~\eqref{eq:ci}) .
\begin{table}[t]
  \centering
  \small
  \resizebox{\columnwidth}{!}{%
  \begin{tabular}{@{}lll@{}}
  \toprule
  Quantity & Symbol & Value \\
  \midrule
  Nominal pitch, site scatter & $d_0$, $\sigma_r$ & $70$~nm, $5$~nm \\
  Minimum distance & $d_{\min}$ & $50$~nm \\
  Own-gate cap.\ (dot / sensor) & $C_{DG}^{ii}$ & $3\pm0.7$ / $5\pm1$ aF \\
  Cross-talk length & $\ell$ & $50$~nm \\
  Mutual cap.\ at $d_0$ (dot--dot / dot--sensor) & $C_m$ & $4\pm2$ / $1.5\pm0.5$ aF \\
  Self cap.\ (dot / sensor) & $C_0$ & $22\pm6.5$ / $1000\pm100$ aF \\
  Capacitance jitter & $\sigma_C$ & $3\%$ \\
  Tunnel coupling at $2r_{\rm dot}$, decay & $t_{\max}$, $\kappa$ & $130~\mu$eV, $0.07$~nm$^{-1}$ \\
  Tunnel-coupling jitter & $\sigma_t$ & $40\%$ \\
  Diamonds per window & $n_\diamond$ & log-uniform $[2.5,5]$ \\
  Resolution (per device) & --- & log-uniform $[128,200]$ px \\
  \bottomrule
  \end{tabular}}
  \caption{Generation parameters of the L configuration (mean $\pm$ standard deviation of the Gaussian draws).}
  \label{tab:gen_params_full}
\end{table}

\paragraph{Tunnel coupling.} Between every pair of working dots the coupling decays exponentially with distance,
\begin{equation}
  t_{ij}=t_{\max}\,e^{-\kappa\,(d_{ij}-2r_{\rm dot})}\,(1+\varepsilon_t),\qquad \varepsilon_t\sim\mathcal{N}(0,\sigma_t^2),
\end{equation}
with $t_{\max}=130~\mu$eV, $\kappa=0.07$~nm$^{-1}$, $r_{\rm dot}=25$~nm (so $t_{\max}$ is the value at the minimum allowed distance $2r_{\rm dot}=d_{\min}$), and a large relative scatter $\sigma_t=0.4$; negative draws are set to zero ($0.5\%$ of the couplings). Because $\tc$ is exponential in $d$ while $d$ itself is normally distributed, the $\tc$ distribution is wide and skewed: nn and nnn couplings (means $35$ and $4.7~\mu$eV) differ by almost an order of magnitude and overlap only in their tails (Fig.~\ref{fig:dataset_hist}j).

\paragraph{Tunnel-coupling convention.} $\tc$ is the off-diagonal element of the charge Hamiltonian between two charge states that differ by one electron hopping
between dots $i$ and $j$, $H = \bigl(\begin{smallmatrix}\varepsilon/2 & \tc\\ \tc
& -\varepsilon/2\end{smallmatrix}\bigr)$, so the anticrossing gap at zero detuning is $2\tc$ (e.g.\ $\tc = 100~\mu$eV $\leftrightarrow$ a $200~\mu$eV gap). Following QDarts \cite{SciPostPhysCodeb.43}, the element is enhanced to $\sqrt{2}\,\tc$ (gap $2\sqrt{2}\,\tc$) when the two dots involved hold an even total number of electrons. The network target is the nominal $\tc$, not the enhanced element.

\paragraph{Rejection of strongly cross-coupled devices.} A device is redrawn if its lever-arm matrix is not diagonally dominant, $\lvert\alpha_{ii}\rvert>\max_{j\neq i}\lvert\alpha_{ij}\rvert$, since its transitions could then not be assigned to a gate; this never occurred in the ensemble shown. Each device is generated from its own seed, which makes the ensemble reproducible.

\paragraph{Scan windows.} For a cut between gates $i$ and $j$ the scan covers $n_\diamond$ Coulomb diamonds, whose size along gate $i$ is $s_i=e/C_{DG}^{ii}$:
\begin{equation}
  v_i\in\Big[\big(\tfrac12-\tfrac{n_\diamond}{2}+0.1\big)s_i+\delta_i^{-},\ \big(\tfrac12+\tfrac{n_\diamond}{2}+0.1\big)s_i+\delta_i^{+}\Big],
\end{equation}
with the same expression for gate $j$, independent edge jitters $\delta^\pm\sim\mathcal{U}(-0.1,0.1)\,s$, and the factor $n_\diamond$ drawn independently for every cut from a log-uniform distribution on $[2.5,5]$ (Fig.~\ref{fig:dataset_hist}k). The origin of the scan is placed by choosing, for each dot $k$, a fraction $f_k\sim\mathcal{U}(0.3,0.7)$ of the way from the empty state to its first transition (Fig.~\ref{fig:dataset_hist}m), so that the first transition lands at a random position inside the frame. The raster resolution is drawn once per datapoint, log-uniformly on the integers $[128,200]$ (Fig.~\ref{fig:dataset_hist}l), and is shared by all cuts of the device. The three cuts $c$--$v$, $c$--$h$, $v$--$h$ are simulated with QDarts including the sensor signal, at $T=0.1$~K ($k_BT\approx8.6~\mu$eV). The sensor dot is compensated against the cross-talk of all plunger gates and held at a fixed detuning from its own transition, so the transitions of the working dots appear as steps on its Coulomb peak. The peak is modelled as a Gaussian in the sensor detuning, with standard deviation $\approx127\,k_BT\approx1.1$~meV. The temperature and the sensor settings are the same for all devices. Because the window is expressed in diamonds, the physical voltage extent differs between cuts and devices; the voltage ranges are passed to the network in the context vector.

\section{Noise levels and line visibility}
\label{app:noise}
\begin{figure}[htb!]
  \includegraphics[width=\columnwidth]{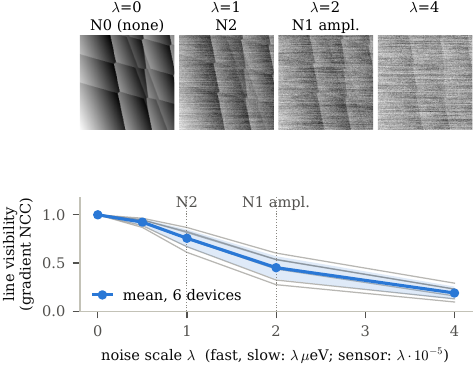}
  \caption{\textbf{Noise levels.} Top: the same c--v CSD with the N2 noise amplitudes scaled by $\lambda$ ($\lambda=1$: N2). Bottom: line visibility $v$ (gradient NCC with the noiseless CSD, mean over three cuts) for six devices (grey) and their mean $\pm$ std (blue).}
  \label{fig:noise}
\end{figure}

To characterise the noise regimes independently of any model, we re-simulate the same devices with the noise of the N2 set (charge noise on the sensor-dot potential, with a fast component that is white from pixel to pixel and a slow Ornstein--Uhlenbeck component with a correlation time of 50 pixels along the scan, both of rms $1~\mu$eV), with all amplitudes scaled by a common factor $\lambda$ (Fig.~\ref{fig:noise}). Here $\lambda=1$ is the N2 level on which QuDSeT-3L-N2 is trained.

\paragraph{Gradient NCC.} Transition lines are where the sensor signal changes abruptly, so we compare CSDs through their gradient magnitude, $g = \lvert\nabla (G_\sigma * I)\rvert$, with $G_\sigma$ a Gaussian of width $\sigma = 1$~px that suppresses pixel-level noise. The line visibility of a noisy CSD $I$ relative to its noiseless version $I_0$ is the normalized cross-correlation of the two gradient maps over all pixels $p$,
\begin{equation}
  v = \frac{\sum_p (g_p - \bar g)(g_{0,p} - \bar g_0)}
            {\sqrt{\sum_p (g_p - \bar g)^2 \, \sum_p (g_{0,p} - \bar g_0)^2}} ,
\end{equation}
so $v = 1$ when every line is reproduced with the same relative strength and $v \to 0$ when the gradient map no longer follows the lines (pure noise). It is insensitive to offset and overall contrast of the sensor signal. The visibility falls to $0.80$ at the N2 level ($\lambda=1$), to $0.52$ at $\lambda=2$, and to $0.23$ at $\lambda=4$, where the lines are barely visible by eye.

\section{Architecture and training details}

\label{app:arch}
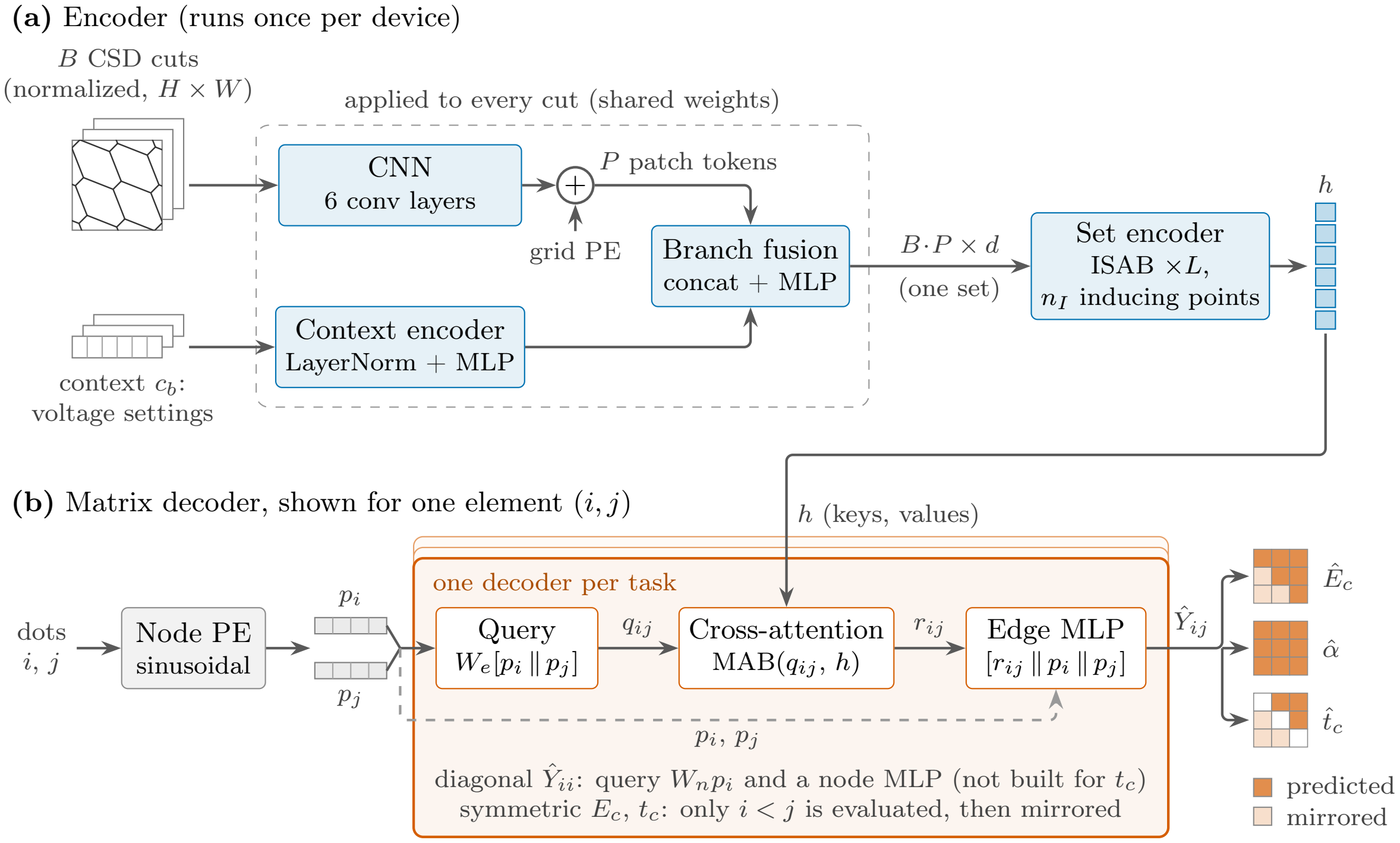
\begin{figure*}[ht!]
{\centering\begin{tikzpicture}[
  font=\fontsize{9}{11}\selectfont,
  >={Stealth[length=2.2mm,width=1.6mm]},
  flow/.style    ={->, thick, black!65, rounded corners=2pt},
  skip/.style    ={->, thick, black!40, dashed, rounded corners=2pt},
  box/.style     ={draw, rounded corners=2pt, align=center, inner sep=3pt,
                   minimum height=9mm},
  shared/.style  ={box, draw=sharedc, fill=sharedc!10, minimum width=22mm},
  taskbox/.style ={box, draw=taskc, fill=white, minimum width=20mm},
  fixed/.style   ={box, draw=black!45, fill=black!5, minimum width=16mm},
  group/.style   ={draw=black!40, dashed, rounded corners=4pt, inner sep=6pt},
  note/.style    ={font=\fontsize{8}{9.5}\selectfont, text=black!75, align=center},
  panel/.style   ={anchor=west, font=\fontsize{9}{11}\selectfont},
]
\definecolor{sharedc}{HTML}{0072B2}   
\definecolor{taskc}{HTML}{D55E00}     

\tikzset{
  pics/csd/.style={code={
    \draw[black!50, fill=white] (-.5,-.5) rectangle (.5,.5);
    \begin{scope}
      \clip (-.5,-.5) rectangle (.5,.5);
      \foreach \i in {-2,...,2} \foreach \j in {-2,...,2} {
        \pgfmathsetmacro\x{.42*\i-.04*\j}
        \pgfmathsetmacro\y{.42*\j-.04*\i}
        \draw[black!80, line width=.45pt]
          (\x-.045,\y-.045) -- (\x+.045,\y+.045) -- ++(.33,-.13)
          (\x+.045,\y+.045) -- ++(-.13,.33);
      }
    \end{scope}
  }},
  pics/ctxvec/.style={code={
    \draw[black!50, fill=white] (-.5,-.12) rectangle (.5,.12);
    \foreach \k in {1,...,5} \draw[black!35] ({-.5+\k/6},-.12) -- ++(0,.24);
  }},
  pics/tokens/.style={code={
    \foreach \k in {0,...,5}
      \draw[sharedc, fill=sharedc!25] (-.11,{.7-.24*\k}) rectangle ++(.22,-.2);
  }},
  pics/pvec/.style={code={
    \draw[black!50, fill=black!8] (-.4,-.09) rectangle (.4,.09);
    \foreach \k in {1,...,3} \draw[black!35] ({-.4+\k*.2},-.09) -- ++(0,.18);
  }},
  pics/outmat/.style={code={
    \foreach \ctype [count=\n from 0] in {#1} {
      \pgfmathtruncatemacro\row{\n/3}
      \pgfmathtruncatemacro\col{mod(\n,3)}
      \if\ctype P\def\cellfill{taskc!70}\else
        \if\ctype M\def\cellfill{taskc!20}\else\def\cellfill{white}\fi\fi
      \draw[black!45, line width=.3pt, fill=\cellfill]
        (.2*\col,-.2*\row) rectangle ++(.2,-.2);
    }
  }},
}

\node[panel] at (-1.0,1.85) {\textbf{(a)} Encoder (runs once per device)};

\foreach \o in {.24,.12} \draw[black!50, fill=white] (\o-.2,\o-.5) rectangle ++(1,1);
\pic at (.3,0) {csd};
\node[note, anchor=south] at (.42,.8) {$B$ CSD cuts\\(normalized, $H\times W$)};

\foreach \o in {.24,.12} \draw[black!50, fill=white] (\o-.2,\o-1.92) rectangle ++(1,.24);
\pic at (.3,-1.8) {ctxvec};
\node[note, anchor=north] at (.36,-2.0) {context $c_b$: \\ voltage settings};

\node[shared, minimum width=27mm] (cnn) at (3.45,0)
  {CNN\\[-1pt]{\fontsize{8}{9.5}\selectfont 6 conv layers}};
\node[shared, minimum width=27mm] (ctx) at (3.45,-1.8)
  {Context encoder\\[-1pt]{\fontsize{8}{9.5}\selectfont LayerNorm + MLP}};
\node[circle, draw=black!65, thick, inner sep=0pt, minimum size=4mm] (plus) at (5.4,0) {$+$};
\node[note] (gpe) at (5.4,-.75) {grid PE};
\node[shared] (fus) at (7.35,-.9) {Branch fusion\\[-1pt]{\fontsize{8}{9.5}\selectfont concat + MLP}};

\draw[flow] (1.1,0)    -- (cnn.west);
\draw[flow] (1.1,-1.8) -- (ctx.west);
\draw[flow] (cnn.east) -- (plus.west);
\draw[flow] (gpe) -- (plus);
\draw[flow] (plus.east) -| node[note, above, pos=.3]{$P$ patch tokens} (fus.north);
\draw[flow] (ctx.east) -| (fus.south);

\node[shared] (enc) at (11.8,-.9)
  {Set encoder\\[-1pt]{\fontsize{8}{9.5}\selectfont ISAB $\times L$,}\\[-1pt]{\fontsize{8}{9.5}\selectfont $n_I$ inducing points}};
\draw[flow] (fus.east) -- node[note, above, pos=.55]{$B\!\cdot\!P\times d$}
                         node[note, below, pos=.55]{(one set)} (enc.west);

\pic at (13.75,-.9) {tokens};
\node[note, anchor=south] at (13.75,-.2) {$h$};
\draw[flow] (enc.east) -- (13.55,-.9);

\node[panel] at (-1.0,-3.55) {\textbf{(b)} Matrix decoder, shown for one element $(i,j)$};

\foreach \o in {.24,.12}
  \draw[taskc!60, fill=taskc!3, rounded corners=3pt] (3.6,-7.25+\o) rectangle (12.0,-4.15+\o);
\draw[taskc, line width=.8pt, fill=taskc!6, rounded corners=3pt] (3.6,-7.25) rectangle (12.0,-4.15);
\node[note, anchor=north west, text=taskc!80!black] at (3.7,-4.2) {one decoder per task};

\node[note, anchor=east] (ij) at (-.15,-5.15) {dots\\$i,\,j$};
\node[fixed] (npe) at (1.15,-5.15) {Node PE\\[-1pt]{\fontsize{8}{9.5}\selectfont sinusoidal}};
\draw[flow] (ij) -- (npe);
\draw[flow] (npe.east) -- (2.45,-5.15);
\pic at (2.9,-4.9) {pvec};  \node[note, anchor=south] at (2.9,-4.8) {$p_i$};
\pic at (2.9,-5.4) {pvec};  \node[note, anchor=north] at (2.9,-5.5) {$p_j$};
\coordinate (cat) at (3.45,-5.15);
\draw[thick, black!65] (3.3,-4.9) -- (cat) (3.3,-5.4) -- (cat);

\node[taskbox, minimum width=18mm] (qry) at (4.75,-5.15) {Query\\[-1pt]{\fontsize{8}{9.5}\selectfont $W_e[p_i\,\|\,p_j]$}};
\node[taskbox] (mab) at (7.75,-5.15) {Cross-attention\\[-1pt]{\fontsize{8}{9.5}\selectfont MAB$(q_{ij},\,h)$}};
\node[taskbox] (mlp) at (10.75,-5.15) {Edge MLP\\[-1pt]{\fontsize{8}{9.5}\selectfont $[r_{ij}\,\|\,p_i\,\|\,p_j]$}};

\draw[flow] (cat) -- (qry.west);
\draw[flow] (qry) -- node[note, above]{$q_{ij}$} (mab);
\draw[flow] (mab) -- node[note, above]{$r_{ij}$} (mlp);
\draw[skip] (cat) |- node[note, below, pos=.75]{$p_i,\,p_j$} (10.75,-5.95) -- (mlp.south);

\draw[flow] (13.75,-1.65) |- (7.75,-3.0) -- node[note, right, pos=.4]{$h$ (keys, values)} (mab.north);

\node[note, anchor=south] at (7.8,-7.2)
  {diagonal $\hat Y_{ii}$: query $W_n p_i$ and a node MLP (not built for $t_c$)\\
   symmetric $E_c$, $t_c$: only $i<j$ is evaluated, then mirrored};

\draw[flow] (mlp.east) -- node[note, above, pos=.6]{$\hat Y_{ij}$} (12.6,-5.15) |- (12.9,-4.35);
\draw[flow] (12.6,-5.15) -- (12.9,-5.15);
\draw[flow] (12.6,-5.15) |- (12.9,-5.95);
\pic at (12.95,-4.05) {outmat={P,P,P,M,P,P,M,M,P}};   
\pic at (12.95,-4.85) {outmat={P,P,P,P,P,P,P,P,P}};   
\pic at (12.95,-5.65) {outmat={Z,P,P,M,Z,P,M,M,Z}};   
\node[note, anchor=west] at (13.6,-4.35) {$\hat E_c$};
\node[note, anchor=west] at (13.6,-5.15) {$\hat\alpha$};
\node[note, anchor=west] at (13.6,-5.95) {$\hat t_c$};

\begin{scope}[shift={(12.95,-6.6)}]
  \draw[black!45, fill=taskc!70] (0,0)    rectangle ++(.2,-.2);
  \node[note, anchor=west] at (.25,-.1)  {predicted};
  \draw[black!45, fill=taskc!20] (0,-.32) rectangle ++(.2,-.2);
  \node[note, anchor=west] at (.25,-.42) {mirrored};
\end{scope}

\begin{scope}[on background layer]
  \node[group, fit=(cnn)(ctx)(fus)(plus)(gpe),
        label={[note]above:applied to every cut (shared weights)}] {};
\end{scope}
\end{tikzpicture}\par}
  \caption{QuDSeT architecture. Each of the $B$ charge-stability-diagram cuts of a device is encoded by a CNN into $P$ patch tokens (with a 2D positional encoding), and its gate settings $c_b$ by a context MLP; the two are concatenated and projected to tokens of width $d$. All $B\cdot P$ tokens form one unordered set, processed jointly by an induced set-attention encoder (ISAB, $L$ layers) into set tokens $h$. For each target matrix, a separate decoder forms one query per matrix element from the positional encodings $p_i, p_j$ of the dots involved and reads $h$ by cross-attention. Outputs are shown for $N=3$: dark cells are predicted, light cells are filled by symmetry, and the diagonal of $t_c$ is not predicted. Blue blocks are shared by all tasks; orange blocks are task-specific.}
  \label{fig:arch}
\end{figure*}

Section~\ref{sec:methods} describes QuDSeT and its training. This appendix adds the details needed to reproduce QuDSeT for our main 3L system, following the data flow of Fig.~\ref{fig:arch}.
\subsection{Network Architecture}

\begin{table}[htb!]
\caption{\label{tab:hyper-parameters}Trainable parameters of QuDSeT-3L by component.}
\begin{ruledtabular}
\begin{tabular}{lrr}
Component                    & Parameters   & Share\\ \hline
CNN $\varphi$                & 1\;579\;296  & 11.2\%\\
Context MLP $\psi$           & 18\;004      & 0.1\%\\
Fusion MLP $\chi$            & 426\;880     & 3.0\%\\
Set encoder ($L=4$ ISABs)    & 6\;350\;848  & 45.0\%\\
Decoder $\Ec$                & 2\;286\;338  & 16.2\%\\
Decoder $\alpha$             & 2\;286\;338  & 16.2\%\\
Decoder $\tc$                & 1\;167\;745  & 8.3\%\\ \hline
Total                        & 14\;115\;449 & 100\%\\
\end{tabular}
\end{ruledtabular}
\end{table}

\paragraph{Cut encoder.} The CNN $\varphi$ of Sec.~\ref{sec:arch} uses $3\times 3$ kernels with one pixel of zero padding. Its six layers have 32, 32, 64, 128, 256 and 512 channels and strides 1, 1, 2, 2, 2 and 2, respectively. Batch normalization computes statistics over all $BM=96$ cuts in a minibatch, so it is also independent of the order of the cuts.

The receptive field of a token, the part of the cut it sees, grows from 3 pixels after the first layer to 35 pixels after the last. A window of 2.5--5 diamonds (App.~\ref{app:dataset}) places the parallel lines of one dot 26--51 pixels apart in the $128\times128$ cut. A single token thus resolves the slope of a line, but the spacing between lines reaches the edge of its receptive field or beyond, so the set encoder must complete it.

This split also has a machine-learning motivation. A Vision Transformer~\cite{ViT} embeds non-overlapping patches with a single linear map and must learn every relation between them from data, which requires much larger training sets or additional techniques~\cite{ViT,ConViT,SmallDataVT,Raghu} . In QuDSeT, $\varphi$ provides local structure, and attention relates tokens within and across cuts.

\paragraph{Position within a cut.} The fixed encoding $g_s$ in Eq.~(\ref{eq:token}) follows Refs.~\cite{Vaswani, ImageTransformer}. For the token in row $a_s$ and column $b_s$ of the $8\times8$ grid ($a_s,b_s=0,\dots,7$), its 512 components are
\begin{equation}
\label{eq:grid_pe}
\begin{aligned}
  g_{s,2m}     &= \sin(\omega_m a_s), &
  g_{s,2m+1}   &= \cos(\omega_m a_s),\\
  g_{s,256+2m} &= \sin(\omega_m b_s), &
  g_{s,257+2m} &= \cos(\omega_m b_s),
\end{aligned}
\end{equation}
with $\omega_m=10^{-m/32}$ and $m=0,\dots,127$. Since $g_s$ is the same in every cut, it marks positions within a cut, while the context $c_b$ marks the cut itself (Sec.~\ref{sec:arch}).

\paragraph{Context and fusion.} The context MLP $\psi$ normalizes $c_b$ with a LayerNorm and has widths $10\to 128\to 64\to 128$. The fusion MLP $\chi$ of Eq.~(\ref{eq:token}) takes the 512 channels of $f_{b,s}+g_s$ and the 128 channels of $\psi(c_b)$ through widths $640\to 512 \to 128 \to 256$, without a normalization layer. In both MLPs, each hidden layer is followed by a ReLU and dropout with probability 0.1.

\paragraph{Set encoder.} The multi-head attention block used in the set encoder and the decoders is
\begin{align}
\mathrm{MAB}(Q,Z) &= \mathrm{LN}\big(H + \mathrm{FFN}(H)\big), \label{eq:MAB}\\
H &= \mathrm{LN}\big(Q + \mathrm{MHA}(Q,Z,Z)\big), \label{eq:H}
\end{align}
where MHA means multi-head scaled dot-product attention of the queries $Q$ to the keys and values $Z$ with $n_\mathrm{h} = 8$ heads of width 32~\cite{Vaswani}, FFN a two-layer perceptron of width 1024 with GELU activation~\cite{GELU}, and LN a layer normalization applied after each residual addition (post-LN), as in the original Set Transformer~\cite{lee_set_2019}. Dropout of 0.1 acts on the attention weights, after the GELU and on the FFN output, and each of the $L = 4$ ISABs has its own $n_\mathrm{I} = 32$ inducing points. Post-LN transformers have large gradients near the output at initialization and need a learning-rate warm-up to train stably~\cite{xiong_layer_2020}. Our 15-epoch warm-up serves this purpose; pre-LN blocks would be the natural choice for deeper encoders.

Deep Sets~\cite{zaheer_deep_2017}, which Sec.~\ref{sec:arch} sets aside, are universal in principle, but representing general set functions with them requires a latent space at least as large as the set~\cite{pmlr-v97-wagstaff19a}. In the ISAB, the inducing points play the role of the latent array of the Perceiver~\cite{Perceiver}: a learned summary through which all tokens communicate. For three cuts, ISAB saves little. With 192 tokens, full self-attention computes $3.7\times10^4$ attention weights per head and block, and ISAB $1.2\times10^4$. The choice is made for larger arrays: when all gate pairs of a ten-dot array are scanned, the 45 cuts contribute 2880 tokens, and full self-attention would need $8.3\times10^6$ weights per head and block against $1.8\times10^5$ for ISAB. Since no parameter depends on $B$ and attention normalizes over the tokens present, the number of cuts is a runtime quantity, and a key mask can exclude padded cuts from every attention over the tokens.

\paragraph{GradNorm.} We define $\theta_s$ as all trainable parameters outside the task decoders, not just the last shared layer as in the original method. At every step, we compute for each task the gradient norm $G_\tau = \lVert \nabla_{\theta_s} (w_\tau L_\tau) \rVert_2$ and the relative training rate $r_\tau = \tilde{L}_\tau / \langle \tilde{L} \rangle$. Here $\tilde{L}_\tau = L_\tau / L_\tau^{(0)}$ is the loss relative to its value at the first GradNorm update, and $\langle \cdot \rangle$ denotes the mean over the three tasks. The weights are then updated by minimizing
\begin{equation}
L_\mathrm{grad} = \sum_\tau \bigl|\,G_\tau - \langle G \rangle\, r_\tau^{\gamma} \,\bigr| \,,
\end{equation}
with $\langle G \rangle$ and $r_\tau$ held constant. A task that trains more slowly than average has $r_\tau > 1$ and is assigned a larger target gradient norm, which raises its weight. The exponent $\gamma = 1.5$ sets the strength of this correction. To keep the weights positive, we parameterize them as $w_\tau = \mathrm{softplus}(\rho_\tau)$, start from $w_\tau = 1$, and renormalize them after each update so that they sum to the number of tasks. The parameters $\rho_\tau$ have their own Adam optimizer~\cite{Kingma2015} with a learning rate of $5 \times 10^{-3}$. The network is then updated with the new weights treated as constants, so GradNorm influences training only through $w_\tau$.

\paragraph{Node encodings and decoders.} The encoding $p_i$ of Sec.~\ref{sec:arch} has 64 components, built from the frequencies $\boldsymbol{\nu}=(\nu_0,\dots,\nu_{15})$ with $\nu_j=1000^{-j/16}$:
\begin{equation}
p_i=\bigl(\sin(\boldsymbol{\nu}\,i),\ \cos(\boldsymbol{\nu}\,i),\
            \mathbf{0}_{16},\ \mathbf{1}_{16}\bigr).
\label{eq:node_pe}
\end{equation}
The encoding is written for two coordinates per dot. For the reported results, the second coordinate is zero, so the last 32 components are constant; run 3L-N0-PE2D (Table~\ref{tab:3L_multiseed}) uses both normalized coordinates of each dot.

The query maps of Eqs.~(\ref{eq:y_ij})--(\ref{eq:y_ii}) are $W_{\mathrm{e}}\in\mathbb{R}^{d\times128}$ and $W_{\mathrm{n}}\in\mathbb{R}^{d\times64}$, and the edge and node queries read $h$ through separate MABs. The read-out MLPs $\mathrm{MLP}_{\mathrm{e}}$ and $\mathrm{MLP}_{\mathrm{n}}$ therefore receive $d+128=384$ and $d+64=320$ inputs. Both have hidden layers of 512, 256, and 64 units, each followed by a ReLU and dropout, and return one number.

\paragraph{Initialization.} Linear layers in the MABs and in $\psi$ start from Xavier-uniform weights and zero biases, and the inducing points are Xavier-uniform as well. Linear layers in $\chi$, $\mathrm{MLP}_{\mathrm{e}}$ and $\mathrm{MLP}_{\mathrm{n}}$ start from Kaiming-uniform weights for ReLU layers and biases of 0.01. The CNN $\varphi$, the query maps $W_{\mathrm{e}}$ and $W_{\mathrm{n}}$, and all normalization layers keep the PyTorch defaults. QuDSeT-3L has 14.1 million trainable parameters (Table~\ref{tab:hyper-parameters}), most of them in attention blocks: about 70\% of each decoder's parameters belong to its MABs.

\section{Zero-shot generalisation: accuracy per sub-system}
\label{app:gen_subsystems}
\begin{figure*}[htb!]
  \includegraphics[width=\textwidth]{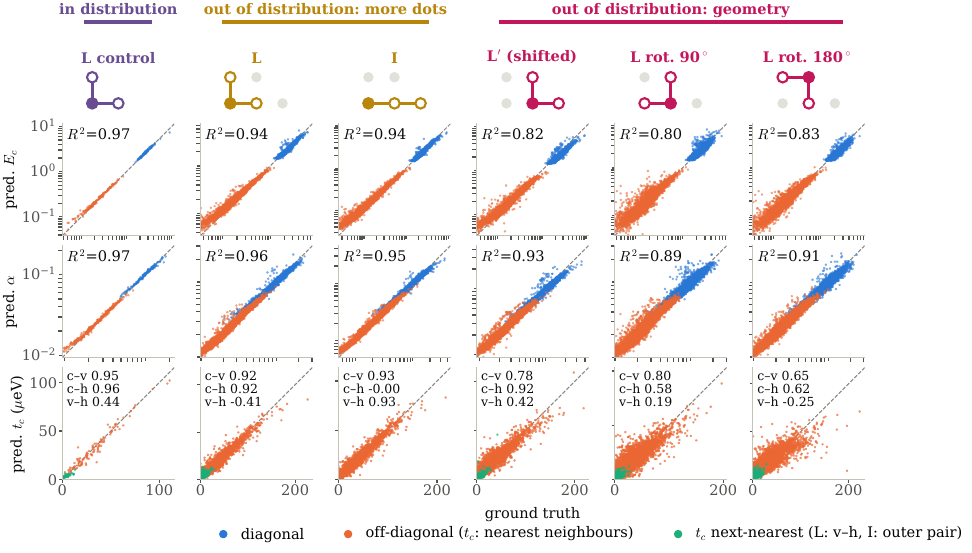}
  \caption{\textbf{Accuracy per sub-system.} Parity of predicted vs.\ true slot elements for the three-dot sub-systems of the five-dot array (2000 devices), with the highlighted dots sketched (filled circle = first slot $c$). Columns are grouped by how far they lie from the training distribution: the 3L control (purple, in distribution); the training L and the I embedded in the five-dot device (gold, out of distribution: more dots); and the shifted L$'$ and the L rotated by $90^\circ$ and $180^\circ$ (crimson, out of distribution: geometry). $\Ec$, $\alpha$: log--log axes, blue diagonal and orange off-diagonal elements, mean element $R^2$. $\tc$: linear axes in $\mu$eV, orange nearest-neighbour and green next-nearest couplings (L: v--h, I: outer pair), $R^2$ per element. The I needs a cut between its outer dots, which no L contains; it is one of the nine CSDs stored per device. Model: 4IL network; test devices and control generated with the 4IL configuration.}
  \label{fig:gen_subsystems}
\end{figure*}

Figure~\ref{fig:gen_subsystems} resolves the five-dot test of Sec.~\ref{sec:res_generalize} by sub-system. Each column is one three-dot patch of the five-dot array, scored on the $3\times3$ block of its own slots, so no averaging over patches enters.

\section{Ablations and robustness}
\label{app:abl_res}
Table~\ref{tab:3L_multiseed} collects the ablations and data variants of QuDSeT-3L. Removing the gate-settings context leaves the charging energies $\Ec$ and tunnel couplings $\tc$ unchanged but degrades the lever arms $\alpha$, which need the voltage scale that only the context supplies. The other two can be read against features fixed in energy (Sec.~\ref{sec:bg_picture}). Global pooling and the 2D positional encoding perform comparably to the baseline. Training on the noisy 3L-N2 set lowers the accuracy of all three tasks, most clearly for the tunnel couplings, and point masking produces the largest drop.
\begin{table*}[tb]
\caption{Ablations and data variants of QuDSeT-3L on the test set, mean $\pm$ standard deviation over three training seeds. The second header row gives the unit of each entry. The upper block changes the network, the lower block the data. $^\dagger$The number of seed vectors in these runs was increased from 4 to 8.}
\label{tab:3L_multiseed}
\footnotesize
\setlength{\tabcolsep}{2.5pt}
\begin{ruledtabular}
\begin{tabular}{l|ccc|ccc|ccc}
 & \multicolumn{3}{c|}{$E_\mathrm{c}$} & \multicolumn{3}{c|}{$\alpha$} & \multicolumn{3}{c}{$t_\mathrm{c}$} \\
Model & MSE & MAE & $R^2$ & MSE & MAE & $R^2$ & MSE & MAE & $R^2$ \\
 & [$10^{-3}\,\mathrm{meV}^2$] & [$10^{-2}\,\mathrm{meV}$] & & [$10^{-5}$] & [$10^{-3}$] & & [$10^{-5}\,\mathrm{meV}^2$] & [$10^{-3}\,\mathrm{meV}$] & \\
\hline
3L-N0 & $8.89\pm0.90$ & $4.44\pm0.24$ & $0.974\pm0.003$ & $1.32\pm0.33$ & $1.96\pm0.21$ & $0.973\pm0.003$ & $2.38\pm0.20$ & $3.08\pm0.22$ & $0.811\pm0.015$ \\
3L-no-ctx & $9.00\pm1.82$ & $4.36\pm0.30$ & $0.974\pm0.003$ & $10.15\pm0.14$ & $6.36\pm0.04$ & $0.781\pm0.003$ & $2.51\pm0.49$ & $3.09\pm0.32$ & $0.810\pm0.029$ \\
3L-N0-pooled$^\dagger$ & $10.26\pm0.88$ & $5.33\pm0.34$ & $0.967\pm0.001$ & $1.47\pm0.11$ & $2.29\pm0.06$ & $0.965\pm0.005$ & $2.56\pm0.22$ & $3.17\pm0.02$ & $0.825\pm0.002$ \\
3L-N0-PE2D & $7.91\pm1.48$ & $4.23\pm0.44$ & $0.977\pm0.005$ & $1.11\pm0.16$ & $1.83\pm0.20$ & $0.973\pm0.005$ & $2.37\pm0.20$ & $3.04\pm0.16$ & $0.820\pm0.010$ \\
\hline
3L-N2 & $49.76\pm2.23$ & $12.08\pm0.03$ & $0.872\pm0.004$ & $5.95\pm0.22$ & $4.45\pm0.06$ & $0.879\pm0.006$ & $7.80\pm0.26$ & $5.65\pm0.06$ & $0.658\pm0.002$ \\
3L-N0-masked & $72.05\pm1.21$ & $15.16\pm0.17$ & $0.812\pm0.002$ & $8.50\pm0.02$ & $5.54\pm0.09$ & $0.827\pm0.003$ & $10.19\pm0.06$ & $6.67\pm0.04$ & $0.633\pm0.009$ \\
\end{tabular}
\end{ruledtabular}
\end{table*}

\section{Benchmark protocols}
\label{app:benchmark}
\begin{figure*}[htb!]
  \includegraphics[width=\textwidth]{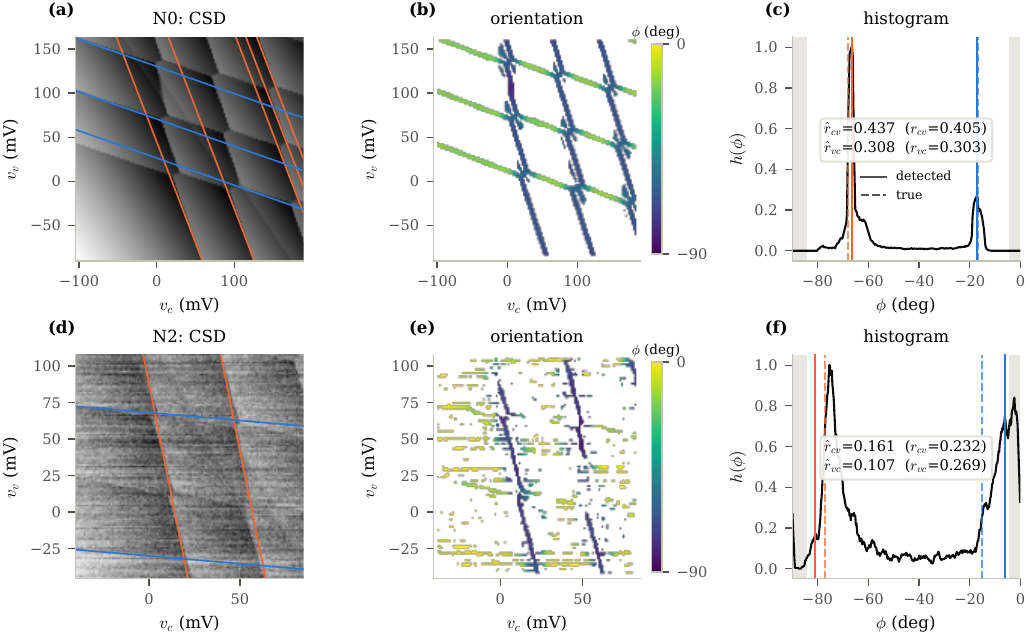}
  \caption{\textbf{Per-CSD line-fit baseline.} The $c$--$v$ cut of the N0 (top) and N2 (bottom) test device whose error on this cut is the median of its $200$-device set. (a,d)~CSD with the detected transition lines of dot $c$ (orange) and dot $v$ (blue). (b,e)~Line orientation $\phi_p$ of the edge pixels, Eq.~\eqref{eq:bl_tensor}. (c,f)~Orientation histogram $h(\phi)$, Eq.~\eqref{eq:bl_hist}, with the detected (solid) and true (dashed) line angles and the resulting ratios, Eq.~\eqref{eq:bl_ratio}; grey bands, near-horizontal and near-vertical orientations, are excluded. With N2 noise the histogram has extra modes: streaks along the scan direction add one near $\phi=0$, which is taken as the shallow family of dot $v$, and a weak shoulder at $\phi\approx-81^\circ$, next to the main peak, is taken as the steep family of dot $c$.}
  \label{fig:baseline}
\end{figure*}
This appendix defines the metrics of Table~\ref{tab:benchmark} and describes a baseline that estimates the lever-arm ratios from one CSD at a time by image processing.

\paragraph{Relative lever arms.} Virtual gates need only the ratios $r_{ij}=\alpha_{ij}/\alpha_{ii}$. The ratio $r_{ij}$ is the slope of the transition lines of dot $i$ in the $(v_i,v_j)$ plane, and it is the off-diagonal element of the virtual-gate matrix in the normalisation of MAViS~\cite{PhysRevX.15.021034}. We report the median of $|\hat r_{ij}-r_{ij}|$ over all off-diagonal elements and test devices.

\paragraph{Virtualised lever arms.} With the predicted lever arms, the virtual axis of dot $k$ is $\bm u_k=\hat\alpha_{kk}\,\hat{\bm\alpha}^{-1}\bm e_k$ (Eq.~\eqref{eq:virt}). In these coordinates the true lever-arm matrix becomes $\bm\alpha\hat{\bm\alpha}^{-1}\hat D$, with $\hat D=\mathrm{diag}(\hat{\bm\alpha})$. Normalising each row by the true diagonal, $D=\mathrm{diag}(\bm\alpha)$, gives
\begin{equation}
  R = D^{-1}\bm\alpha\,\hat{\bm\alpha}^{-1}\hat D ,
\end{equation}
which is the identity for a perfect prediction. $R$ is unchanged when the prediction errs by a per-dot factor, $\hat{\bm\alpha}\to\Lambda\hat{\bm\alpha}$ with $\Lambda$ diagonal, and in particular by the common scale $\eta$. Writing $\bm\alpha=D(\mathbb 1+\rho)$ and $\hat{\bm\alpha}=\hat D(\mathbb 1+\hat\rho)$, with $\rho_{ij}=r_{ij}$ for $i\neq j$, gives $R\approx\mathbb 1+\rho-\hat\rho$ to first order. The off-diagonal elements are therefore the slope errors, $R_{ij}\approx r_{ij}-\hat r_{ij}$, and the residual tilt below restates the slope error.

\paragraph{Residual tilt.} The transition lines of dot $i$, plotted against the virtual gates of dots $i$ and $j$, are tilted from the virtual axis by $\theta_{ij}=\arctan(|R_{ij}|/R_{ii})$. Without virtualisation, $R=D^{-1}\bm\alpha$ and $\theta_{ij}=\arctan|r_{ij}|$, with a median of $15^\circ$ on our test devices. The tilts in Fig.~\ref{fig:virt} are measured in the same way, from the true lever arms along the predicted virtual axes.

\paragraph{Test sets and literature values.} The QuDSeT-3L values pool the three seeds on $1000$ in-distribution test devices each, and the QuDSeT-3L-N2 values use its $4000$ test devices. All six off-diagonal elements of the $3\times3$ block are included. For TRACS we quote the median slope error reported in Ref.~\cite{marchand2025end}: $0.022$ on the simulated test set and $0.031$, $0.039$ and $0.015$ on experimental devices A--C. For MAViS we quote the standard deviation of the last two correction matrices over refinement rounds ($\approx0.03$), which the authors describe as an average detection error. It is an indicative figure for barrier-to-plunger virtualisation rather than for plunger lever arms~\cite{PhysRevX.15.021034}. MAViS uses CNN pixel classifiers trained on simulated QFlow data.

\paragraph{Per-CSD line-fit baseline.} The baseline reads one CSD $I(v_a,v_b)$ at a time and has no trainable parameters; all constants are fixed and identical for the N0 and N2 sets. It is a variant of the line detection of Ref.~\cite{mills2019computer}, with a structure-tensor orientation histogram~\cite{bigun1991multidimensional} in place of the Hough transform. The map is high-passed to remove the smooth sensor background, and an edge map is built from the gradient magnitude $|\nabla I|$, keeping pixels above a percentile threshold. With $x=v_a$, $y=v_b$ and $\nabla$ in voltage units, the local line orientation at pixel $p$ follows from the structure tensor,
\begin{equation}
  J=G_\rho*\big(\nabla I\,\nabla I^T\big),\qquad
  \phi_p=\tfrac12\operatorname{atan2}\big(2J_{xy},\,J_{xx}-J_{yy}\big)+\tfrac{\pi}{2},
  \label{eq:bl_tensor}
\end{equation}
i.e.\ perpendicular to the dominant gradient. The orientations of the edge pixels are collected in a magnitude-weighted histogram, smoothed with a kernel $K$,
\begin{equation}
  h(\phi)=\sum_p|\nabla I_p|\,K(\phi-\phi_p),
  \label{eq:bl_hist}
\end{equation}
and its steepest and shallowest local maxima, $\phi_a$ and $\phi_b$, are taken as the two line families. Along a transition of dot $a$ its electrochemical potential is constant, $\alpha_{aa}\,dv_a+\alpha_{ab}\,dv_b=0$, so the line has slope $\tan\phi_a=-1/r_{ab}$; along a transition of dot $b$, $\tan\phi_b=-r_{ba}$. Hence
\begin{equation}
  \hat r_{ab}=-\cot\phi_a,\qquad \hat r_{ba}=-\tan\phi_b ,
  \label{eq:bl_ratio}
\end{equation}
and the steeper family belongs to dot $a$ because $|r_{ab}|<1$. Figure~\ref{fig:baseline} shows these steps for two test devices. A cut counts as failed, and returns no estimate, if no two modes pass the bounds on slope, weight and histogram contrast, or if the edge map is too sparse. We evaluate $200$ devices per set, three cuts each, so that every dot pair is swept once, and use $\hat\alpha=\hat r$ in the metrics, since $R$ is invariant to a per-dot scale. The N0 devices are taken from the in-distribution test split; the N2 devices are newly generated. Medians are taken over the devices for which all three cuts were estimated ($168$ N0, $160$ N2). On the same $200$ devices QuDSeT-3L gives $0.0094$ and $0.54^\circ$ (N0) and $0.0112$ and $0.71^\circ$ (N2). The constants were checked on five of the N0 devices and on no N2 data. The baseline does not estimate $\tc$.

\clearpage
\hypersetup{urlcolor=black}
\bibliographystyle{apsrev4-2}
\bibliography{references}

\end{document}